# Weaker Press Freedom, Not AI Readiness, Is Associated With Higher Use of AI Chatbots for News

Cuihua Shen[1]*, Chaeeun Ko[1], Jaeho Cho[1], Richard Fletcher[2]

[1]University of California, Davis, United States

[2]University of Oxford, United Kingdom

*Corresponding author: Cuihua Shen, cuishen@ucdavis.edu

# Abstract

AI chatbots are a new digital intermediary for news, yet the macro factors shaping their use globally remain poorly understood. A compensation account suggests greater AI news use where institutional journalism is weaker, whereas a diffusion account predicts greater use where AI readiness and national income are higher. We test both accounts in a preregistered analysis of Reuters Institute Digital News Report data, comprising 98,603 respondents in 2026 and 98,043 in 2025 across 48 countries. In a held-out 2026 confirmation sample, weekly AI news use was higher in countries with lower press freedom ($OR = 0.82$, 95% CI [0.74, 0.92]), while contrary to the diffusion account, AI news use was lower or flat where AI readiness and income are higher. Both associations with press freedom and AI readiness replicated in the 2025 wave. Weaker press freedom was also associated with higher social media and search-based news use, and AI news users had broader institutional news repertoires than non-users. Together, AI news use appears more closely associated with the national information environment than with technological readiness.

Reliable information about public affairs is critical to democracies, and democratic media performance and democratization have historically advanced together (Arendt, 2026). Across countries, news use is associated with political knowledge and democratic participation, and the association is generally stronger where the press is freer (Norris, 2008) and the public is well served by strong public media (Iyengar et al., 2010; Park & Gil de Zúñiga, 2021). Understanding how people access news and how this is changing therefore provides critical insights into the amount of public information citizens encounter, their ability to evaluate such information, and the effect this has on the democratic health of societies.

Few citizens can observe or verify current events independently. People therefore always depend on a variety of gatekeepers to find, verify, and interpret information on their behalf. Journalists and news organizations have long served as what we might think of as primary gatekeepers, collecting, selecting and disseminating the news to the public (Kohring & Matthes, 2007; Shoemaker & Vos, 2009). More recently, however, a range of digital intermediaries such as social media networks, video networks, and search engines (often collectively referred to as platforms) now increasingly act as secondary gatekeepers, adding a further layer of selection and dissemination to that provided by primary gatekeepers (Schaetz et al., 2025; Wallace, 2018).

Across the markets surveyed by the Reuters Institute Digital News Report in 2026, social media and video networks (54%) overtook both television (52%) and news organizations’ own websites and apps (51%) as the single most widely used news source, while interest in news fell from 59% to 46% between 2021 and 2026, and 42% of people said that they often or sometimes avoid the news (Egan et al., 2026). Meanwhile, countries differ substantially in the proportion of audiences who access social platforms for news and whether they still go directly to news organizations, even where platform use itself is near-universal (Nielsen & Fletcher, 2023).

AI chatbots such as ChatGPT and Gemini are the latest digital intermediary to enter the already weakened and uneven news environment. Across the same markets surveyed by the Reuters Institute, weekly use of AI chatbots for news rose from 7% to 10% between 2025 and 2026 and reached 16% among people under 35 (Egan et al., 2026). Like other digital intermediaries, AI chatbots offer a form of epistemic delegation: entrusting some of the work of finding, interpreting, or evaluating information to an intermediary. Epistemic delegation is a common practice in the digital era and not unique to AI, as people have long relied on others' recommendations and heuristic cues rather than independently vetting every claim (Metzger et al., 2010). AI adds a conversational layer to this existing division of informational labor. Bartsch and colleagues (2025) distinguish an audience's recognition of epistemic authority (perceived advantage in knowledge) from the actual knowledge advantage that would justify the authority, and argue that intermediaries are actors that can connect or separate the two by endorsing unrecognized authorities and correcting false authorities.

AI chatbots are a unique intermediary because they integrate a wide range of epistemic tasks to produce a comprehensive yet often opaque answer. Whereas search engines and social platforms typically route attention to original sources and narratives and allow users to evaluate the information directly (Chan et al., 2025; Fletcher & Nielsen, 2019), a chatbot instead folds discovery, selection, synthesis and presentation seamlessly into a single interaction, overtaking part of the evaluative and interpretive work previously done by users. Yet using AI chatbots for news is far from a monolithic practice. People use them for a variety of tasks, including summarizing news stories, answering follow-up questions, and finding or evaluating sources (Egan et al., 2026), each reflecting a different form and degree of epistemic delegation. Research shows that chatbot answers are less diverse than the top five search results for the same question

(Y. Yu et al., 2026). An international audit of several AI assistants documented problems with sourcing, accuracy, and the representation of news content (BBC & European Broadcasting Union, 2025). Meanwhile, the presence of citations increased trust in chatbot answers even when those citations were irrelevant (Ding et al., 2025). Together, the emerging evidence highlights the urgent need to understand how much people rely on AI chatbots for news, the specific epistemic tasks they outsource to AI, and the national and institutional contexts.

Who uses AI chatbots for news, and where, remains largely unexplained. Existing studies document descriptive uptake (Egan et al., 2026; Fletcher & Nielsen, 2024; Gottfried et al., 2026; Morosoli et al., 2026; Simon et al., 2025) and identify individual-level predictors such as perceived credibility, comfort, ethical trust and competence trust in AI systems (Chan, 2026; Wang & Yu, 2026). Meanwhile, substantial country-level variations exist, and AI news adoption also tracks a country’s existing reliance on search engines, social platforms and aggregators (Ross Arguedas, 2026). While these existing studies establish that both individual and national institutional predictors are important, they are typically examined in isolation. Less clear is whether national and institutional conditions are associated with AI news use once individual differences are accounted for and whether it distinguishes AI from other news intermediaries.

There are (at least) two plausible reasons why the macro environment matters for individual news use, and each implies a different link between national conditions and individual behavior (Pan & McLeod, 1991). First, the strength of the news environment structures alternatives to AI news use, as well as the resources available for users to evaluate AI-provided information. Like other digital intermediaries, AI chatbots do not produce news on their own. Journalists and news organizations, as the primary gatekeepers, supply the stories AI chatbots ingest and synthesize, as well as the evidence against which chatbots’ output can be cross-checked by users. The conditions of producing and accessing journalism vary greatly across media systems (Hallin & Mancini, 2004), and comparative research suggests that the historical strength of national newspaper markets may lead to lower levels of news platformization and high levels of direct access to news websites or apps (Nielsen & Fletcher, 2023). Where institutional news provision is weak, people may redistribute their news use toward non-institutional sources, including AI and other digital intermediaries. We therefore expect a compensation mechanism, that AI news use is inversely associated with the institutional strength of a country’s news environment, and test whether any such relationship is specific to AI or shared with other non-institutional channels.

Second, the national environment determines the economic and technological infrastructure that users rely upon for AI access. Adoption of generative AI is higher in the Global North than in the Global South, and the gap is widening (Microsoft AI Economy Institute, 2025). Public awareness of AI also tracks national wealth (Poushter et al., 2025). A diffusion mechanism therefore predicts that AI news use should be highest where income and AI readiness are greatest. Still, aggregate adoption rates can obfuscate application-specific use of AI. For example, research on Microsoft Copilot shows that schooling- and work-related use is more common in lower-income countries, while leisure-related use is more prevalent in higher-income countries (Daepp & Slaughter, 2026). Therefore, we test two different macro predictions. Compensation predicts greater AI news use in weaker news environments (H1), and diffusion predicts greater AI news use in wealthier countries with more AI readiness (H2).

We address these questions with a preregistered analysis of the Reuters Institute Digital News Report, an annual cross-national survey of online news audiences. The data cover 98,603 respondents in 2026 and 98,043 in 2025, the only two waves to measure weekly use of AI chatbots for news across 48 countries and 55 language markets. Through a split-sample design, we developed all model specifications on the exploration half of the 2026 wave and tested the preregistered hypotheses on the sealed confirmation half, and then used the 2025 wave as an out-of-sample replication.

Here we show that AI chatbot news use is unambiguously higher in countries with lower press freedom, as well as in countries with lower national income and AI readiness, contrary to what a diffusion account would predict. In other words, AI news use is primarily associated with the state of the news media rather than the broader uptake and availability of the technology. The press-freedom association persists across both waves, in models with the stricter AI-as-main-news-source outcome operationalization and multiple alternative freedom measures, and every leave-one-country-out specification. Meanwhile, the same pattern is found with social media news and search engine news, reflecting AI as part of a broader attention shift toward non-institutional channels rather than a special case. At the individual level, AI news users draw on a wider, not narrower, institutional news repertoire than non-users, and where the press is less free, users more often delegate more tasks to AI, including evaluating a news source, the task closest to the appraisal that journalism would otherwise perform. Lastly, trust and use do not always co-occur, as many users distrust AI news but use it anyway, and the trust–use association is steeper where the press is freer. Together, our findings suggest that AI news use is not merely a question of individual attitudes or adoption, and its specific delegation practices and societal consequences must be understood within the broader technological, institutional and media environment in which people seek and evaluate information.

# Results

Our data come from the Reuters Institute Digital News Report (DNR), an annual cross-national survey of online news audiences commissioned by the Reuters Institute for the Study of Journalism and fielded by YouGov. We analyze its 2026 and 2025 waves, the only two in which the survey measured the use of AI chatbots as a source of news in the previous week. The 2026 wave was fielded in January and February 2026 and covers 98,603 respondents across 48 countries; the 2025 wave was fielded in the same window a year earlier and covers 98,043 respondents in the same countries. Seven countries are surveyed in two languages each and modeled as separate language markets nested within countries. However, the analysis is typically presented at the country level due to the absence of predictors at the country-market level. Data from Kenya, Nigeria, South Africa and India are representative of a younger and more educated English-speaking population rather than the national population.

## Use of AI Chatbots for News Is Unevenly Distributed Across Countries and Age Groups

In the 2026 wave, 9.8% of respondents reported using an AI chatbot for news in the previous week (9.9% unweighted). The spread across markets is wide: 32.0% in the English-language Nigerian market, 25.8% in the English-language Kenyan market and 21.5% in the English-language Indian market, against 5.0% in Germany, 4.8% in Finland and 3.8% in the United Kingdom (Figure 1, Panel a). The 2025 wave shows the same shape at a lower overall level (6.9% weekly use, 6.8% unweighted). AI news use is steeply age-graded, with use among 18- to 24-year-olds (17.2%) more than five times that of adults aged 65 and older (3.4%) in 2026 (Figure 1, panel b).

The DNR samples are drawn from online panels using nationally representative quotas, and online populations may skew younger and more educated, especially in lower-income countries. Because AI news use declines sharply with age, cross-country differences may partly reflect sample composition rather than genuine differences in use. We applied direct standardization to the pooled age distribution to test this, and results remained essentially unchanged: raw and age-standardized market prevalences correlate at $r = .99$, and the same countries and markets anchor both ends. A stricter outcome, naming an AI chatbot as the single main source of news, is an order of magnitude rarer (1.4% in 2026, 1.0% in 2025) and shows the same steep age gradient (Supplementary Table 2).

## Use of AI Chatbots for News Is Higher Where Press Freedom Is Lower

Our preregistered primary test examined whether individual use of AI chatbots for news was higher in countries with lower press freedom, by regressing AI news use on the Reporters Without Borders (RSF) Press Freedom Index, controlling for internet penetration and ten individual-level covariates, fitted on the sealed confirmation half ($n = 33,702$ respondents in 46 countries and 53 markets). At the mean covariate profile, predicted AI news use is 9.6% at one standard deviation below the press-freedom mean (16.9 points on RSF’s 0 to 100 scale), and 6.7% at one standard deviation above it ($OR = 0.82$, 95% CI 0.74 to 0.92, $p < .001$). At two standard deviations from the mean, the contrast is larger: predicted AI news use is 11.5% at two standard deviations below the mean, near Turkey, the lowest observed value in the sample, compared with 5.6% at two standard deviations above the mean, beyond Norway, the highest observed value (Figure 2). The pattern replicates in the 2025 wave ($OR = 0.84$, 95% CI 0.75 to 0.94, $p = .0028$).

The corroborating measure, Varieties of Democracy (V-Dem) freedom of expression index, shows the same patterns in both waves ($OR = 0.87$, 95% CI 0.78 to 0.96 in 2026; 0.89, 95% CI 0.80 to 0.98 in 2025), as does a broader freedom in the world index from Freedom

House (Figure 3). The finding is highly robust to different model specifications and country exclusions: across a preregistered multiverse of 36 press-freedom specifications the median odds ratio is 0.80 (Supplementary Figure 1a and Note 8), omitting countries one at a time moves the 2026 estimate only between 0.80 and 0.84 and the 2025 estimate between 0.82 and 0.87, and in neither wave does any single omission move the interval across 1 (Extended Data Figure 1).

Re-estimating the same primary test with a smaller and much stricter outcome, naming AI as the single main source of news, at roughly a 1% base rate, reproduces the direction in both waves. In 2026, predicted main-source AI use is 1.05% at one standard deviation below the press-freedom mean and 0.57% at one standard deviation above it ($OR = 0.74$, 95% CI 0.63 to 0.86, $p < .001$); in 2025 the corresponding values are 0.55% and 0.34% ($OR = 0.79$, 95% CI 0.68 to 0.92, $p = .0017$).

## AI News Use Is Mostly Lower Where AI Readiness and GDP Are Greater

We next tested whether AI news use is higher where a country’s supply of and readiness for AI are greater. The result clearly contradicts the diffusion account in both waves: AI readiness gives $OR = 0.82$, 95% CI 0.74 to 0.91, $p < .001$ ($n = 34,519$ in 47 countries) in 2026, corresponding to predicted AI news use of 9.5% at one standard deviation below the AI readiness mean and 6.6% at one standard deviation above it, and $OR = 0.86$, 95% CI 0.78 to 0.95 in 2025. The GDP model matches at $OR = 0.81$, 95% CI 0.73 to 0.89. AI use for news is therefore higher, not lower, where the infrastructure and supply of AI are weaker. The parallel result on the stricter outcome, AI as main news source, shows an identical pattern (2026: $OR = 0.80$, 95% CI 0.69 to 0.92, $p = .002$; 2025: $OR = 0.86$, 95% CI 0.76 to 0.99, $p = .032$; Figure 3).

Press freedom and AI readiness correlate at 0.58 across countries, and the registered models enter each separately. We then fitted post hoc models on the full 2026 wave that enter both measures together, with the full control set (Supplementary Table 18). Entered jointly, the press-freedom association remains robust ($OR = 0.85$, 95% CI 0.75 to 0.96), whereas the AI readiness association weakens and its 95% confidence interval includes 1 ($OR = 0.92$, 95% CI 0.81 to 1.04). Adding internet penetration left press freedom in place ($OR = 0.86$, 95% CI 0.76 to 0.97) and moved readiness closer to 1 ($OR = 0.97$, 95% CI 0.84 to 1.12). The 2025 wave showed the same pattern (press freedom 0.81, 95% CI 0.72 to 0.92; AI readiness 0.98, 95% CI 0.87 to 1.11), as did models entering GDP per capita in place of readiness (2026: press freedom 0.86, 95% CI 0.76 to 0.98; GDP 0.89, 95% CI 0.79 to 1.01), and a post hoc multiverse that adds press freedom to every H2 specification (Supplementary Note 8; Supplementary Figure 1 panels e and f). Therefore, in all registered and post hoc tests, we found no support for the diffusion account. The inverse AI readiness association with AI news use was supported in the registered tests, but appears largely accounted for by press freedom in post hoc tests where both press freedom and AI readiness were entered jointly.

## Not Specific to AI: News Access Shifts Toward Non-Institutional Sources as a Class

Is the press-freedom gradient specific to AI news use, or does it instead describe a broader class of digital intermediaries, of which AI is a new entrant? The registered source-discriminant test refits the primary specification with the outcome replaced by news access through social media and search, respectively. Press freedom is inversely associated with all three digital intermediaries at comparable magnitude, in both the 2026 confirmation half (AI chatbots 0.79, 95% CI 0.71 to 0.89; social media 0.76, 95% CI 0.67 to 0.87; search engines 0.85, 95% CI 0.76 to 0.95) and the 2025 full wave (AI chatbots 0.82, 95% CI 0.73 to 0.91; social media 0.75, 95% CI 0.65 to 0.87; search 0.81, 95% CI 0.72 to 0.91). The pattern therefore reflects a general digital intermediary substitution: weaker press-freedom environments are associated with greater reliance on digital intermediaries for news, with AI chatbots as one recent instance rather than a distinct case, at least in this respect.

A post hoc extension on the full 2026 wave fits the same model to every news source measured in the survey (Figure 4, panel a). Every non-institutional news source is negatively associated with country press freedom, while a composite of the eight core institutional channels points the opposite way ($OR = 1.39$, 95% CI 1.21 to 1.60). Predicted use of any of the eight core institutional news sources rises from 83.1% one standard deviation below the freedom mean to 90.5% above it, while AI news use falls from 10.1% to 6.9% across the same span.

Meanwhile, AI news users draw on a wider, not narrower, institutional channel repertoire than non-users ($OR = 1.58$, 95% CI 1.55 to 1.62 in 2026; 1.58, 1.54 to 1.62 in 2025), and the advantage holds across the press-freedom range: the AI-news use by press-freedom interaction is reliably below 1 but modest (0.89, 95% CI 0.87 to 0.91 in 2026; 0.86, 0.84 to 0.87 in 2025), so AI news users’ repertoire edge is somewhat larger where the press is less free and does not reverse across the observed range (Figure 4, panels b and c). People who use AI for news are therefore adding it to a broad institutional news diet, rather than displacing one for the other.

## In Less Free Countries, People Ask Chatbots to Do More With News, Including Evaluating Sources

A post hoc test further examined the specific tasks that AI news users delegate to AI, and whether that varies with press freedom. The 2026 wave asked AI news users which of seven news tasks they had done with a chatbot, from summarizing a story to asking it to find or evaluate a news source (see Methods). Among AI news users, every one of the seven tasks is more common where the press is weaker: summarize a story 0.86, 95% CI 0.76 to 0.97; give the latest news 0.89, 95% CI 0.80 to 1.00; ask a follow-up question 0.92, 95% CI 0.85 to 1.00; turn text into audio or video 0.84, 95% CI 0.73 to 0.98; make a story easier to understand 0.88, 95% CI 0.77 to 1.01; ask how the news media works 0.82, 95% CI 0.71 to 0.95; and find or evaluate a news source 0.83, 95% CI 0.75 to 0.91 (Figure 5). In particular, asking a chatbot to find or evaluate a source represents epistemic delegation in the strict sense, with predicted use of 38.3% one standard deviation below the press freedom mean against 29.9% one standard deviation above it, a difference of 8.5 percentage points. In other words, in weak institutional news environments, people are more likely to delegate the appraisal of news sources to AI chatbots.

## People Rely on AI News They Distrust, and Greater Trust Does Not Mean Less Checking

We grouped participants along two dimensions, whether they used AI chatbots for news and how much they trusted it, which yielded a six-cell matrix (Figure 6, panel a): among users, the *confident delegator* who trusts AI news (4.3%), the *ambivalent delegator* at the trust midpoint (3.2%) and the *resigned delegator* who distrusts AI news but relies on it anyway (2.4%); among non-users, the *trusting non-user* (15.2%), the *neutral non-user* (35.9%) and the *distrustful avoider* who neither uses nor trusts AI news (39.0%). Among AI news users specifically, 43.5% are confident delegators, 32.6% ambivalent, and 23.9% resigned, so close to a quarter of users rely on AI news they distrust.

Demographically, resigned delegators are the youngest of all six cells (mean age 37, versus 39 for confident delegators) and report lower household income, lower general news trust, lower news interest and lower political interest than confident delegators. Behaviorally, 28.1% of resigned delegators report “rarely or never” clicking through original sources linked in a chatbot’s answers, against 10.3% of confident delegators ($OR = 2.70$, 95% CI 2.10 to 3.45 relative to confident delegators, with the full control block), and resigned delegators are more likely to name AI as their single main news source (16.2% vs 11.9% for confident delegators).

Further, resigned delegators endorse a narrower range of the seven news tasks than confident delegators (1.78 versus 2.61 on average), and are less likely to endorse every individual task (Figure 6, panel b).

A registered confirmatory test on the 2026 confirmation half showed that the odds of resigned relative to confident delegation are higher in freer countries ($OR = 1.28$, 95% CI 1.14 to 1.43, $p < .001$; predicted share 27.2% one standard deviation below the press-freedom mean versus 38.0% one standard deviation above it). Users in freer information environments more often rely on AI news they distrust, while confident delegation concentrates where the environment is weaker. However, the 2025 replication test has the same sign but an interval that includes 1 ($OR = 1.14$, 95% CI 0.99 to 1.31), and the finding disappears under two alternative trust cutpoints (Supplementary Note 4 & Table 13).

We tested whether users who trust AI news check sources less by modeling non-verification. Greater trust in AI news predicts clicking through more often, not less ($OR = 0.69$ for non-verification, 95% CI 0.60 to 0.80, $p < .001$; $n = 1,866$ in 26 countries). However, non-verification behavior is not conclusively associated with press freedom ($OR = 1.11$, 95% CI 0.95 to 1.30; Supplementary Table 15).

Lastly, we tested whether individual trust in AI news moderates the relationship between AI news use and press freedom. Individual trust in AI news is itself a strong correlate of AI news use: a one standard deviation increase in a respondent's trust in AI news is associated with 69% higher odds of AI news use in the 2026 confirmation half ($OR = 1.69$, 95% CI 1.63 to 1.76), and the 2025 wave reproduces this finding on its AI news comfort analogue ($OR = 1.65$, 95% CI 1.60 to 1.70). This link steepens where the press is freer: the press-freedom by trust interaction is positive in both waves ($OR = 1.07$, 95% CI 1.03 to 1.11; 1.10, 95% CI 1.06 to 1.13 in 2025), so in freer environments trusting AI news is more tightly coupled to actually using it, whereas where the press is more constrained, AI use is less contingent on whether the user trusts AI.

# Discussion

AI chatbots are the latest class of digital intermediaries to which people delegate epistemic tasks as they seek and evaluate information, yet the conditions associated with AI news uptake remain poorly understood. Our pre-registered analysis offers a comprehensive examination of the technological and institutional environment that may shape the use of AI chatbots for news, drawing on two waves of the Reuters Digital News Report data with more than 190,000 participants. The findings reveal considerable country-level heterogeneity in AI news uptake. AI news use was more common in countries with less press freedom, adjusting for individual demographic and attitudinal differences, whereas country per-capita wealth and AI readiness were inversely associated with AI news use, contrary to what a diffusion account would predict. In post hoc models with both press freedom and AI readiness, this inverse association appeared largely accounted for by press freedom.

In 2026, predicted weekly AI news use falls from 9.6% at one standard deviation below the press-freedom mean to 6.7% at one standard deviation above it. The press freedom association persists across both waves and survives alternative country-level freedom measures, the stricter AI-as-main-news-source outcome operationalization, and every country omission. This pattern is consistent with compensation mechanisms typical of challenging news environments: where established news provision is compromised, citizens naturally turn to digital intermediaries to seek and evaluate information. Meanwhile, our evidence does not support the diffusion account, and instead shows that a country’s general technological capacity is a poor predictor of, and should be decoupled from, application-specific use of that technology.

While country-level AI readiness measures provide an overall picture of technology supply, it may mask individual access to AI chatbots or their perceived alternatives for news access.

Notably, the press freedom association was not unique to AI. Our preregistered digital source-discriminant test demonstrates that press freedom was negatively associated with social media and search news use about as strongly as with AI news use in both waves. A post hoc extension to every news source shows a clear country-level compensation pattern: the share of people using at least one of the eight institutional news sources rises with press freedom, while every non-institutional channel, including AI, moves in the opposite direction. Therefore, in weaker press freedom environments, people have greater reliance on non-institutional sources as a class, to which AI chatbots belong as the newest member. This pattern is consistent with the alternative news literature. Media skeptics may shift toward non-mainstream outlets rather than withdrawing from news consumption entirely (Andersen et al., 2023; Fletcher & Park, 2017; Tsfati & Cappella, 2003), and platformization of news is inversely associated with the historical strength of newspaper markets (Nielsen & Fletcher, 2023). AI chatbots may therefore fill a niche already created by perceived institutional gaps, alongside social platforms and search engines.

Our post hoc analysis also reveals a supplementation process at the individual level: AI news users rely on a wider, not narrower, institutional news source repertoire than non-users in both waves, across the observed press freedom range. AI news is likely an enrichment to an already expansive news diet rather than a displacement. This finding resonates with existing evidence that users who access news through search engines tend to have more balanced and diverse news repertoires (Fletcher & Nielsen, 2018), consuming news on one platform tends to go with consuming more on others rather than less (Fletcher & Nielsen, 2017; Yang & González-Bailón, 2025), and alternative-news orientation can supplement rather than replace mainstream news consumption (Andersen et al., 2023). This means that individual-level supplementation with AI news within countries can coexist with a broad non-institutional compensation across countries, predicting greater demand for AI assistance where journalism is weaker, without requiring that individuals replace traditional journalism with AI. While our data do not offer granular measures of time and attention allocation to AI relative to other news sources, the exploratory task analysis nonetheless provides a glimpse of the extent of specific tasks delegated to AI. Users in less free press environments more often ask chatbots to find or evaluate a news source, positioning AI as a powerful intermediary in identifying and validating epistemic authorities (Bartsch et al., 2025).

Use of AI chatbots for news does not equal trust. Almost a quarter of AI news users reported distrust, consistent with the long-standing observation that audiences consume news they do not fully trust (Strömbäck et al., 2020; Tsfati et al., 2026; Tsfati & Cappella, 2003). Research shows that distrust is a multidimensional construct that includes skepticism, which is associated with more news exposure, and cynicism, which is associated with lower exposure (Otto et al., 2026), a distinction that the survey data did not capture. We name the use-but-distrust group “resigned delegators,” and compared with confident delegators, they have lower news interest and less frequent clicking through to original sources. Therefore, greater trust in AI news and habitual checking can coexist, although it is unclear whether clicking reflects curiosity or attempted confirmation, or whether clicking results in better protection against misinformation, as searching to evaluate a false claim can raise its perceived veracity when low-quality results fill a data void (Aslett et al., 2024), and narrow queries shaped by prior beliefs limit belief updating in search engines and chatbots (Leung & Urminsky, 2025). Moreover, the institutional environment also modulates the relationship between trust and use: the association between trust and chatbot news use is stronger in freer press environments. This finding is consistent with the evidence that ethical trust more strongly predicts acceptance of AI-generated news in freer societies (Wang & Yu, 2026), suggesting that the meaning of trust as well as the needs served by the same chatbot may differ where independent journalism is plentiful and where it is constrained.

The findings remind us that although platformization is clearly a global phenomenon, the speed and scale of the change, and the underlying causes, vary. The value of broad, cross-country research is that it provides a glimpse of this variation, while highlighting the risks of extrapolating findings from a small number of countries in well-studied regions. AI is a technology that can be used in near limitless ways, but the findings suggest it would be a mistake to assume that these uses are globally homogeneous or driven solely by technological capabilities and affordances. Rather, the social, geographical, political, and historical factors that have always shaped people’s relationship with technology continue to matter.

This study has a number of limitations. The cross-sectional nature of the survey data does not allow us to isolate the causal effects of press freedom and other macro-environmental conditions. Online quota samples have limited generalizability, especially where internet access is uneven. Design weights (for descriptive estimates and a sensitivity refit) and age standardization were applied to partially address these issues, but they cannot recover people absent from the sampling frame. Measurement and coverage further limit our conclusions about task delegation. Weekly AI use does not reveal the frequency or accuracy of individual interactions. The 2025 wave asked about comfort with AI news, not trust, and a single-item trust measure is insufficient to distinguish various forms of distrust identified in previous research (Liu et al., 2026; Otto et al., 2026). The source-clicking questions covered only 31 markets, omitting many high-use Global South countries, where verification practices may differ (R. P. Yu, 2025; Zhu et al., 2026), and did not elaborate on whether clicking improves the accuracy of information.

Additionally, our outcome is deliberately narrow. Following DNR’s definition, AI news use means the intentional use of standalone AI chatbots for news, not exposure to AI-generated answers within search engines such as Google’s AI Overviews or AI Mode. AI summaries are also unlikely to have featured prominently in respondents’ news search during the study period, because Google has largely withheld AI answers from hard news queries (Egan et al., 2026, p. 9; Newman et al., 2025, p. 30). Therefore, the survey measure leaves out AI’s broader role in news production and intermediation. Our estimates are best read as a lower bound on AI’s presence in people’s news use.

To address these limitations, future research should connect institutional conditions with objective behavioral interactions with AI chatbots to make stronger causal claims about attitudes, specific delegation decisions, and individuals’ informational outcomes. Survey panels linked to people’s interaction records could test whether perceived gaps in news provision precede specific delegation tasks to AI. Additionally, cross-national experiments could assess whether verification practices could improve citizens’ political knowledge and discernment. As AI becomes increasingly embedded into our information ecosystems, understanding the antecedents and consequences of AI as a news intermediary requires situating people’s specific epistemic delegation behaviors within the economic, technological, and media environment.

# Methods

As the study analyzes existing survey data and country-level macro data, it is considered non-human subjects research (IRB# 2465295-1) at University of California, Davis.

## Data and Samples

The Reuters Institute Digital News Report (DNR) is an annual cross-national survey of online news audiences commissioned by the Reuters Institute for the Study of Journalism and fielded by YouGov (Egan et al., 2026). The 2026 and 2025 waves are the only waves that include information on the use of AI chatbots as a source of news, and are used in this study. They were fielded in January and February of 2025 and 2026, and comprise 98,043 and 98,603 respondents, respectively, across the same 55 language-markets in 48 countries. Seven countries include two separate language-markets each (Supplementary Note 1). We treat these as distinct survey units because the questionnaire differs, while assigning both units the same country-level predictors.

Respondents are drawn from online panels rather than by probability sampling. Samples are assembled using nationally representative quotas, and data in every market are then weighted to targets based on census or industry-accepted data (Egan et al., 2026). Because the sampling is non-probability, a conventional margin of error is not defined, and the Reuters Institute advises against interpreting differences of two percentage points or less. Full quota details are in Supplementary Note 1.

Three features of the sample are addressed in model specification rather than weighting. The samples represent online rather than national populations, so country internet penetration was controlled for in most models (see Supplementary Note 1). Data from India, Kenya, Nigeria and South Africa represent younger English-speakers only, who are typically more educated and affluent than the national population. Respondents in India and Kenya could complete the survey in Hindi or Swahili, but the vast majority chose English (Egan et al., 2026). We therefore report leave-one-country-out refits for every primary test. Quota sampling equalizes marginal but not joint composition, and online news environments stratify on education more strongly than offline ones (Kalogeropoulos et al., 2026), which is why individual education and income are adjusted for throughout. Supplementary Note 1 provides sampling details.

Design weights are used for descriptive prevalence estimates, where the target is a population quantity. Hypothesis tests are unweighted because demographic variables are included as controls (see Estimation), with a weighted refit reported as a sensitivity check (Supplementary Note 1).

## Preregistration, Split-Sample Design, and Replication

We preregistered the analysis with a split-sample design. Before any modeling, we split the 2026 wave 50/50 at the respondent level, stratified by language-market, using a fixed seed, giving an exploration half ($n = 49,318$) and a confirmation half ($n = 49,285$). The assignment is committed with a SHA-256 digest, and a load-time guard halts the analysis if the digest, the confirmation count or the separation of the two halves fails to verify (Supplementary Note 3). All hypotheses, model specifications, control sets, random-effects structures, moderator editions and decision rules were developed on the exploration half, frozen and preregistered (https://aspredicted.org/mb5n9f.pdf), and then applied once to the confirmation half (see Supplementary Note 2). The 2025 wave was not opened until the 2026 confirmatory analysis was complete. It serves as an independent replication rather than as a second confirmation sample.

## Individual-Level Measures

*Use of AI chatbots for news* is the primary outcome for H1 and H2. It is the AI option of the multiple-response news source battery asked of all respondents: "Which, if any, of the following have you used in the *last week* as a *source of news*? Please select all that apply." The option reads "Generative AI chatbots to get news such as ChatGPT, Gemini, or Perplexity", with market-specific example brands (0 = not selected, 1 = selected). This measure does not include AI mode or AI summaries appended at the top of search queries, which, in most cases, were not enabled by Google for news searches at the time of DNR surveys (Egan et al., 2026, p. 9; Newman et al., 2025, p. 30).

*AI as main news source* is the secondary confirmatory outcome. It is the AI option of the single-choice item "You say you’ve used these sources of news in the *last week*, which would you say is your MAIN source of news?", asked of respondents who named at least one source. Respondents who named no source are coded 0.

*Other news sources* are included in a preregistered source-discriminant test as well as post hoc analysis as comparison outcomes. The preregistered panel includes *social media*, which is the "social media" option of the same last-week source battery, and *search engines,* which is coded 1 if the respondent selected either search item of "Thinking about how you got news online (via computer, mobile or any device) *in the last week*, which were the ways in which you came across news stories?", namely "Used a search engine (e.g. Google, Bing) and typed in a keyword for the name of a particular website" or "...typed in a keyword about a particular news story".

The post hoc channel panel spans the full class of news sources the survey measures, including AI, social media and search as described above, and eight core institutional sources from the last-week news source battery (TV news bulletins, 24-hour news TV, radio news, printed newspapers, printed magazines, and the websites or apps of newspapers, of news magazines, and of TV/radio broadcasters; see Figure 4; “Other news websites” was excluded from the post hoc panel because it can be either institutional or non-institutional news source).

We fit the primary specification once to each source, and once to a binary composite that is 1 if the respondent used any of the eight institutional sources. The panel is fitted on the full wave in both years.

*Trust in AI news* is measured by the AI news item in the following statement: “I think I can trust news in answers from *AI chatbots* most of the time”, answered from 1 = strongly disagree to 5 = strongly agree. We categorized trust into three groups: distrust (1 to 2), neutral (3), and trust (4 to 5). Crossing these three groups with the binary AI news use outcome gives a six-cell typology of use and trust (Supplementary Note 4). The 2025 wave carries no AI-trust item, so we substitute a declared analogue, comfort with AI-produced news (“Mostly by artificial intelligence (AI) with some human oversight”, 1 = very comfortable to 5 = very uncomfortable).

*Non-verification* derives from the item asked of AI news users: "You said earlier in the survey you have used an AI chatbot for news in the last week... How often, if at all, do you click through to the original sources that are sometimes linked to in the responses?" It is coded 1 for "rarely" or "never" and 0 for "always", "often" or "sometimes". The option "I don't typically see links to original sources" is set to missing in the primary coding and to 1 in a preregistered alternative coding; "don't know" is missing in both. The item was fielded in 31 of the 55 markets, a set that excludes much of the high-use Global South, so this test runs on a range-restricted set of countries and is reported as such throughout.

*The chatbot-task battery* was analyzed in a post hoc analysis and records what AI news users do with a chatbot, and is fielded in the 2026 wave only, in 45 of the 48 countries. Users are asked which of seven news tasks they have done, each phrased as "I asked it to ...": summarize a news story, give me the latest news, ask a follow-up question about a news story, make a story easier to understand, turn an article between text and audio or video, ask how the news media works, and find or evaluate a news source (0 = not selected, 1 = selected per item).

*Controls* are entered in every model, following the covariate set used in comparable cross-national work (Chan, 2026; Fletcher et al., 2025; Kalogeropoulos et al., 2026): age (centered at 45, per decade, with a quadratic term), gender, education, household income (low, medium, high), interest in news, interest in politics, left-center-right ideology, general trust in news ("I think you can trust most news most of the time", 1 to 5), and social media news use (except where social media news use is itself an outcome). Don't-know codes were set to missing rather than imputed.

## Country-Level Measures

We use three measures of the freedom of a country's information environment. The primary measure is the Reporters Without Borders World Press Freedom Index (Reporters Without Borders, 2025, 2026), following similar cross-national work (Chan, 2026; Wang & Yu, 2026). The Varieties of Democracy freedom-of-expression index (V-Dem Institute, 2026) and Freedom House Freedom in the World index (Freedom House, 2025, 2026) are included as corroborating and robustness measures. All three are reported for every primary test. They measure progressively broader constructs, from the working conditions for journalism through state repression of expression to broad political rights, and the RSF and V-Dem indices correlate at $r = .79$ across our 48 countries, so they agree substantially but are not substitutes (Supplementary Note 6).

AI readiness is the mean of the standardized IMF AI Preparedness Index (International Monetary Fund, 2023) and the standardized Oxford Insights Government AI Readiness Index (Oxford Insights, 2024). Neither source covers all 48 countries on its own and together they do.

Development and internet penetration are log GDP per capita at purchasing power parity, and ITU internet-use share, both from the World Bank (World Bank, 2026). All country-level predictors are z-scored across the 48 countries (see Supplementary Note 6). Press freedom and AI readiness correlate at $r = .58$ across the 48 countries, which is low enough to enter them together. AI readiness and log GDP per capita correlate at $r = .88$, so those two are never entered in the same model (Supplementary Table 3).

### *Matching Each Index Edition to Its Wave*

Each of these indices is published annually and describes a period that ends before it is published. We instead pair each wave with the most recent edition whose measurement period closes before that wave's fieldwork begins. RSF states that each edition describes the calendar year preceding its publication (Reporters Without Borders, 2025, 2026). The 2026 RSF edition therefore describes calendar 2025 and is the primary measure for the 2026 wave, and the 2025 edition (calendar 2024) is the primary measure for the 2025 wave. The V-Dem freedom-of-expression index is drawn from release v16, and the 2026 wave is paired with the 2025 country-year and the 2025 wave with the 2024 country-year V-Dem data. Freedom in the World index, whose editions describe the preceding calendar year, is matched the same way: the 2026 edition (evaluating calendar 2025) for the 2026 wave and the 2025 edition (calendar 2024) for the 2025 wave. Results using other editions are reported as robustness checks in Supplementary Note 8.

## Estimation

All hypothesis tests are binomial generalized linear mixed models, fitted with lme4::glmer in R 4.6.1. The registered primary estimator is unweighted, because the design weights adjust the sample on age, gender, region and education, and these variables are already in the model as controls. A weighted refit is reported as a sensitivity check, and its coefficients are close to the unweighted ones (Supplementary Note 1). Models fitted to all respondents include random intercepts for both country and language-market, with markets nested in countries. Models fitted only to AI news users include a country intercept only: the registered tests of resigned versus confident delegation and of non-verification, and the post hoc models of chatbot tasks and of the use-by-trust typology. We report Wald 95% confidence intervals, exact $p$ values, and Nakagawa marginal and conditional $R^2$.

## Data Availability

The DNR survey data are available by request from the Reuters Institute. All country-level moderator data are publicly available as described in Methods. Upon acceptance, we will share the analysis scripts needed to collect country-level measures and reproduce all figures and tables. Analyses were run in R 4.6.1 with lme4 2.0.6. The full computational environment is described in Supplementary Note 7.

## Human Ethics and Consent to Participate Declarations

This study is a secondary analysis of existing survey data from the 2025 and 2026 waves of the Reuters Institute Digital News Report, collected online by YouGov on behalf of the Reuters Institute for the Study of Journalism, combined with publicly available country-level indicators. The University of California, Davis Institutional Review Board reviewed the study and determined that it constitutes non-human subjects research (IRB# 2465295-1); no further ethics approval was therefore required. The authors had no contact with survey respondents and did not collect any data. Consent to participate was therefore not applicable to the present analysis.

## AI Disclosure

Claude Opus (4.8 and 5.5) assisted with developing the analysis pipeline and drafting Methods, Results, and Supplementary Materials. The authors reviewed and revised all AI-assisted code and text. All other sections were human-written. The authors take full responsibility for the content.

## Funding

This research was supported by Google UK as part of the Google News Initiative.

## Author Contributions

Conceptualization and study design: C.S., C.K. Data curation: C.S., R.F. Formal analysis: C.S., C.K. Funding acquisition: R.F. Writing – original draft: C.S. Writing – review & editing: C.S., C.K., J.C., R.F.

## Competing Interests

The authors declare no competing interests.

**Figure 1**

*AI News Use by Country and by Demographic Subgroup, Raw and Age-Standardized, Both Waves*

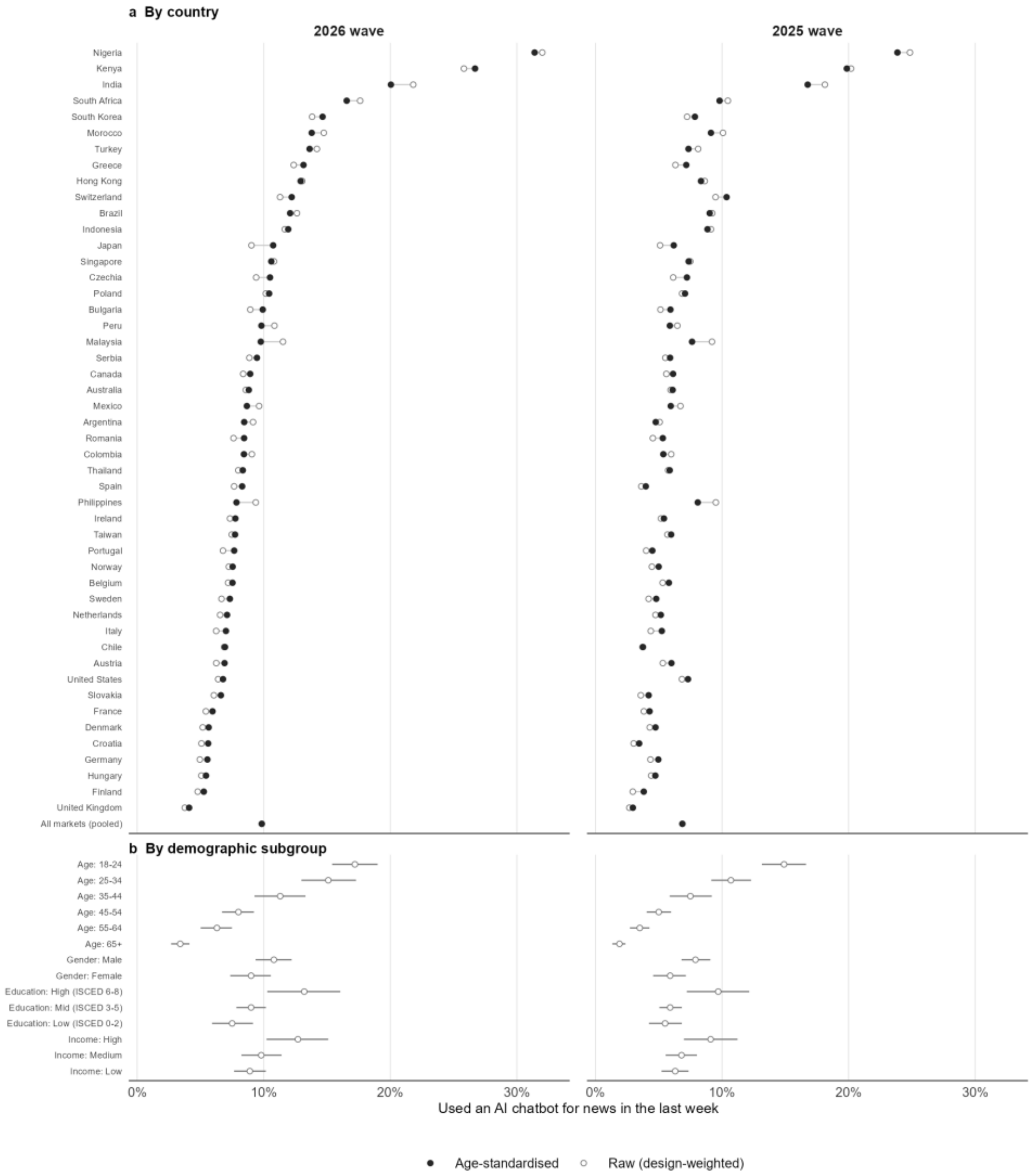

*Note.* Panel a (by country): share of respondents reporting use of an AI chatbot for news in the previous week, by country, for the 2026 wave ($N = 98,603$) and the 2025 wave ($N = 98,043$). Filled points are shares directly standardized to each wave's pooled age distribution; open points are the design-weighted raw shares. Countries are ordered by the 2026 age-standardized share. The 48 countries collapse the 55 language-markets; the full market breakdown for both waves is Supplementary Table 1. Panel b (by demographic subgroup): The subgroup rate is a design-weighted mean of AI news use, with design-based 95% confidence intervals (horizontal bars): the SE of each weighted proportion with country as the primary sampling unit (Taylor linearization).

**Figure 2**

*Predicted AI News Use Across Press Freedom, With Observed Country Rates (Registered Primary Model)*

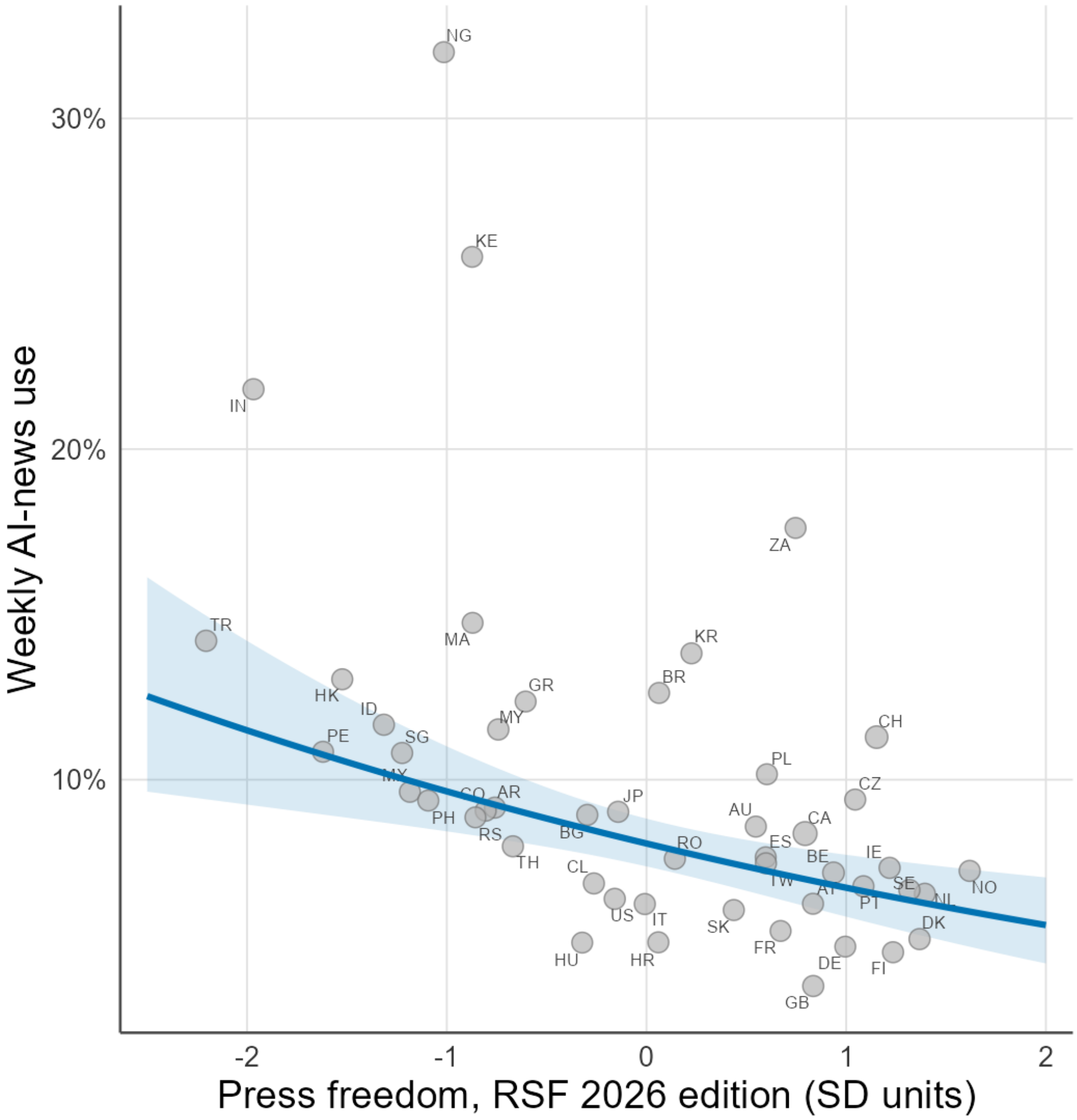

*Note.* The blue line is the predicted probability of AI news use across the RSF Press Freedom Index (2026 edition), from the preregistered primary binomial GLMM on the sealed confirmation half ($n$ = 33,702) in 46 countries and 53 markets, evaluated at the mean covariate profile with random effects at zero. The band is the Wald 95% interval. Hong Kong was excluded from the model due to missing political ideology from the survey, and Taiwan was excluded due to missing country-level internet penetration. Each grey point is one country's observed, design-weighted AI news use on the full 2026 wave; 48 countries (including Hong Kong and Taiwan) are plotted as points.

**Figure 3**

*Country-Level Associations for Every Macro Predictor, on Weekly AI News and AI as Main News Source, for Both Waves*

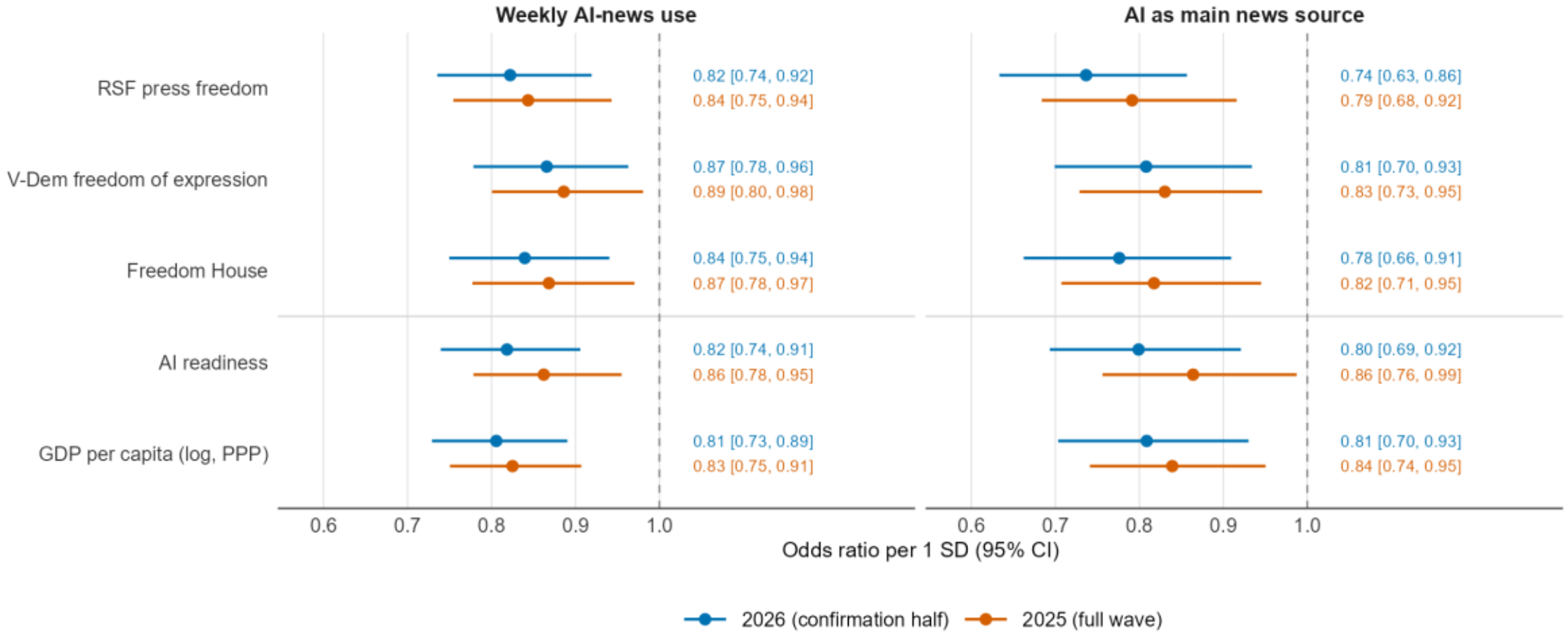

*Note.* Each predictor is entered one at a time, not jointly. The three freedom measures are each taken on their wave-matched edition. AI readiness (IMF AIPI + Oxford GARI composite) and GDP per capita (log, PPP) equal to the z-scored natural log of GDP per capita at purchasing-power parity are single cross-sectional measures with no wave-specific edition. Freedom models carry the internet-penetration control; the development models omit it due to high correlation. Estimation samples are the sealed 2026 confirmation half and the full 2025 wave. Every association is negative (OR below 1) in both panels and both waves. All five predictors for 2026 are registered confirmatory or robustness models. For 2025, RSF and AI readiness are the registered secondary-DV mirrors; V-Dem, Freedom House and GDP on the main-source outcome are post hoc and not preregistered.

**Figure 4**

*News Sources and the Institutional Repertoire Around AI News Use*

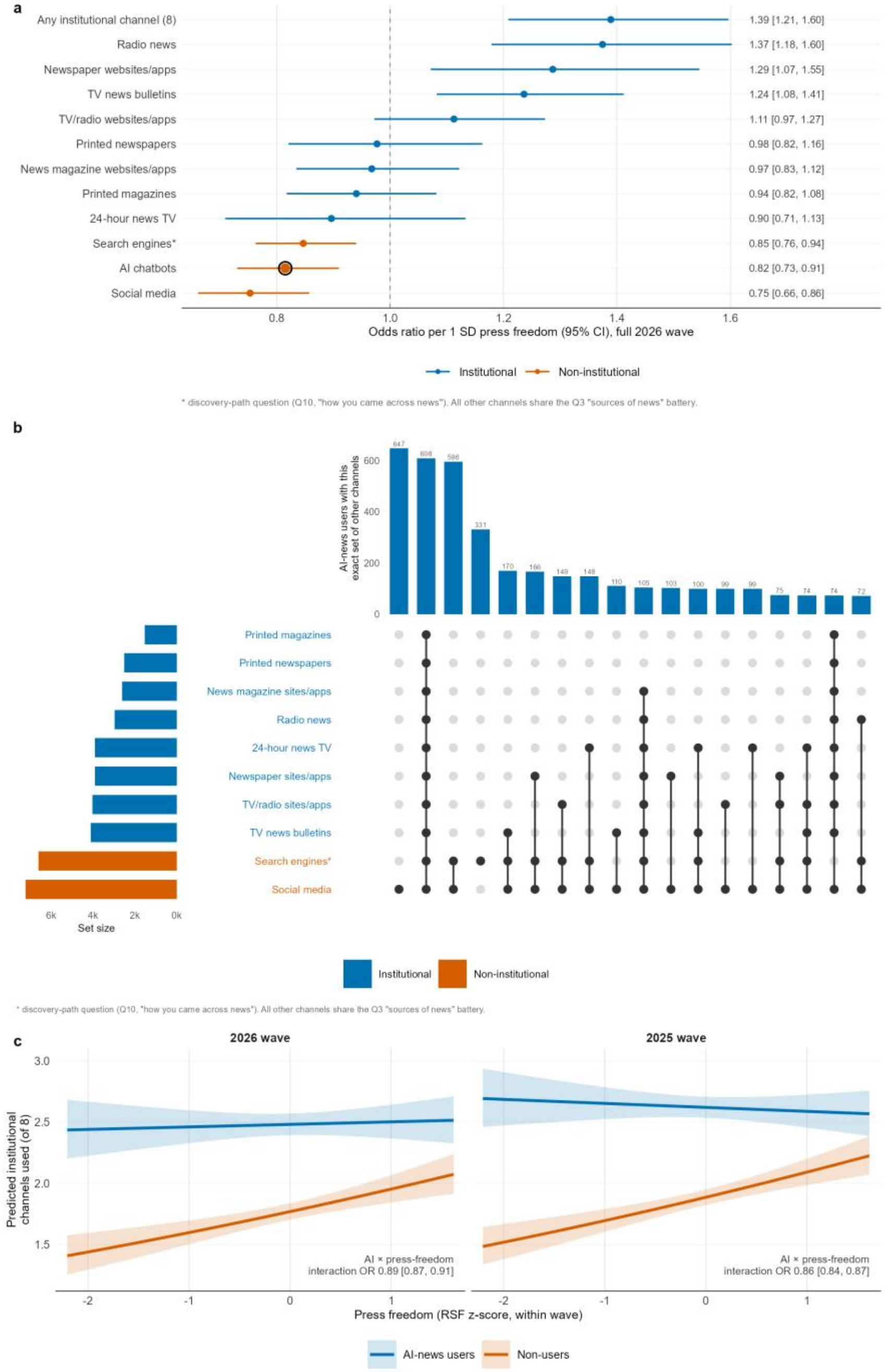

*Note.* (a) The odds ratio per 1 SD of press freedom for every institutional and non-institutional news channel use (full 2026 wave). (b) The exact set of other news channels AI news users also use (full 2026 wave); (c) The AI-use × press-freedom interaction on institutional-repertoire breadth, both full waves with 95% confidence bands. *Search comes from a separate module, while the others share the "sources of news" battery.

**Figure 5**

*The Tasks AI News Users Use AI for (Full 2026 Wave)*

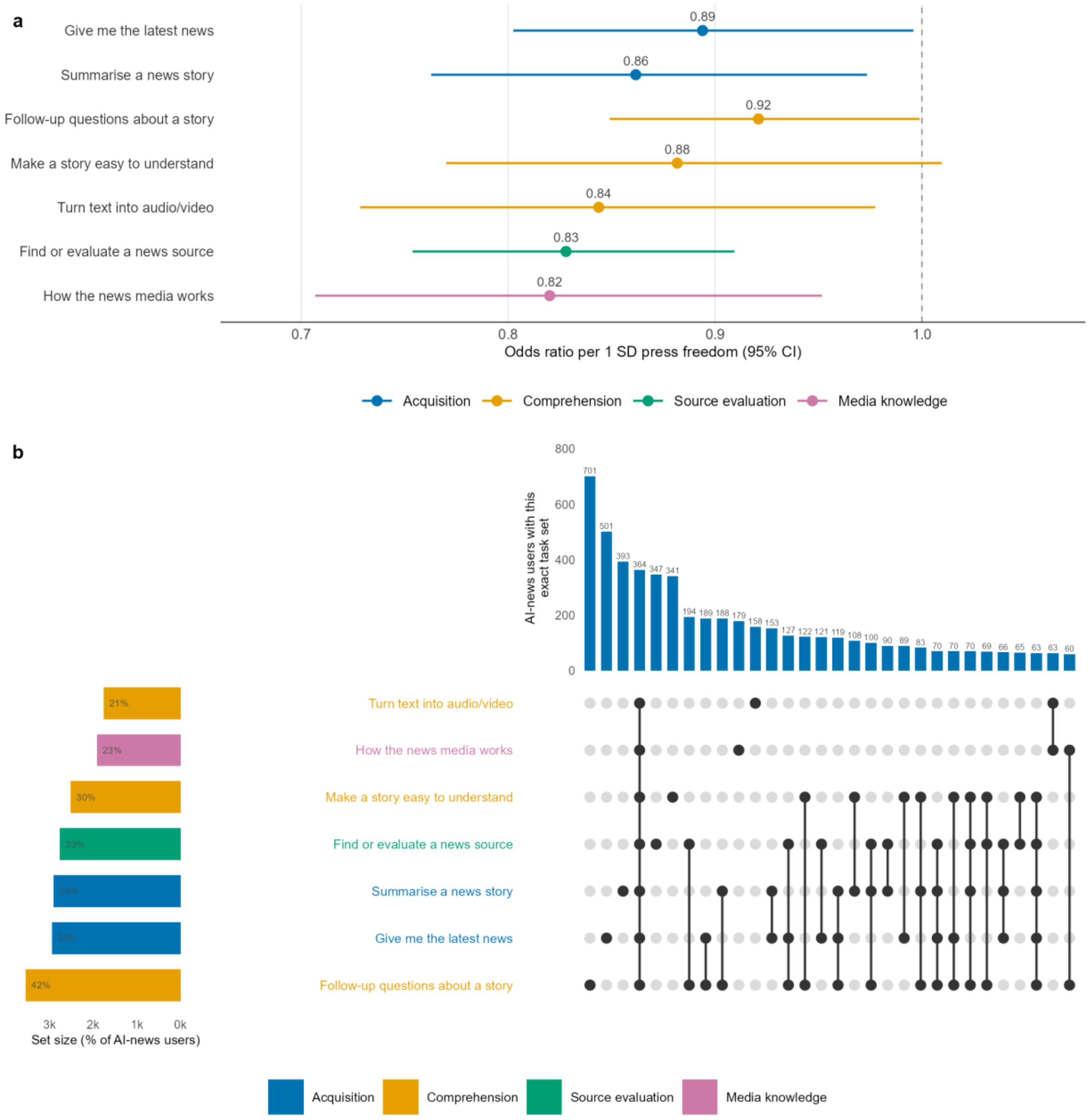

*Note.* (a) The odds ratio per 1 SD of press freedom for every AI chatbot task (full 2026 wave); (b) the AI chatbot task co-endorsement by users. The left-hand set-size bars are annotated with the unweighted share of AI news users who report the task.

**Figure 6**

*AI News Use x AI Trust Typology and Delegator Behavior*

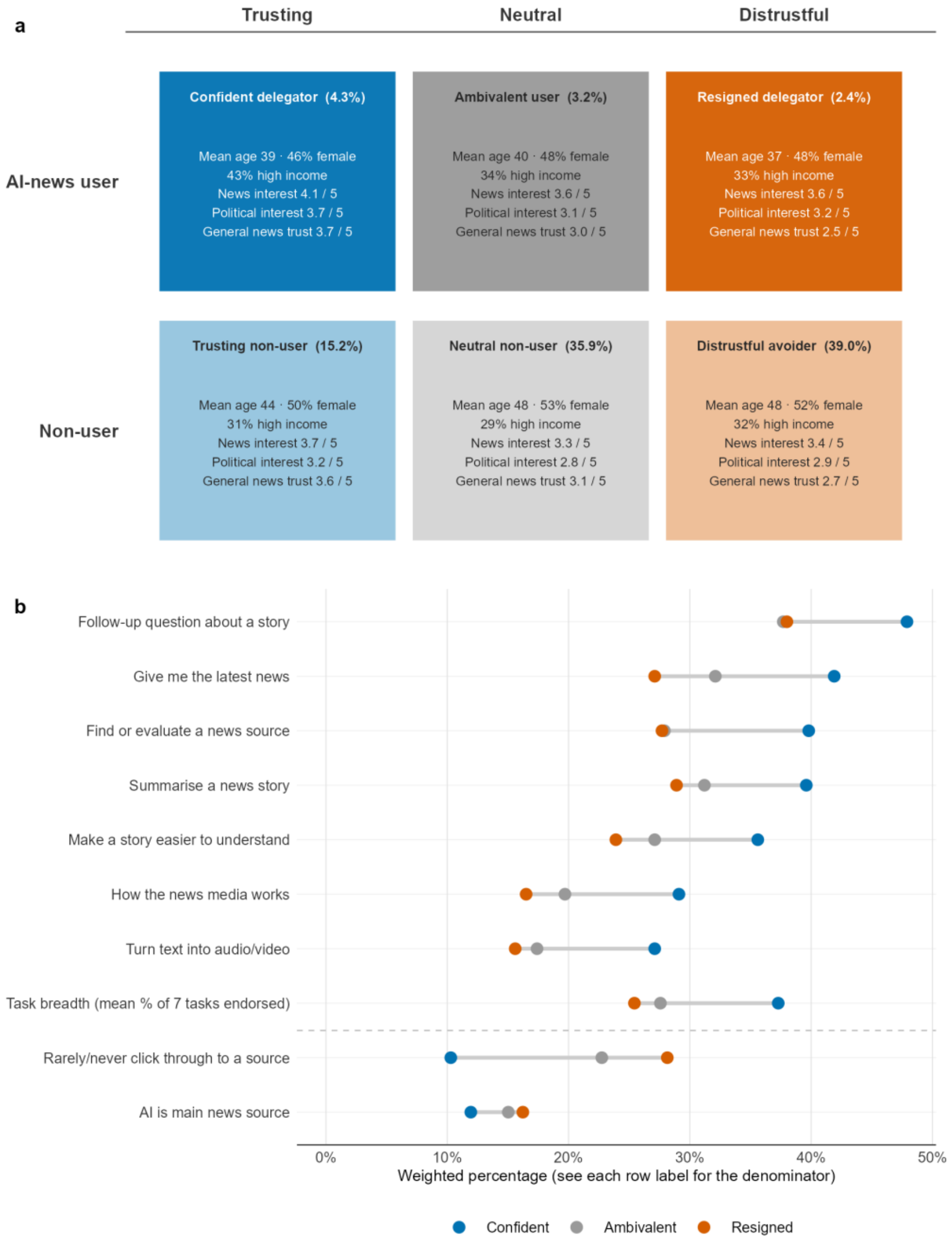

*Note.* (a) The six-cell AI news use × trust matrix: rows are AI news use (user on top, non-user below), columns are trust in AI news (trusting, neutral, distrustful), each cell carrying its share of the full 2026 sample and profile. (b) Weighted percentage of each AI news delegator type endorsing the seven tasks, and, below a dashed separator, the weighted percentage of those who rarely/never click through to a source (non-verification) and of those AI is the main news source.

## Extended Data Figure 1

*Leave-One-Country-Out Estimates for the Registered Primary Model, Both Waves*

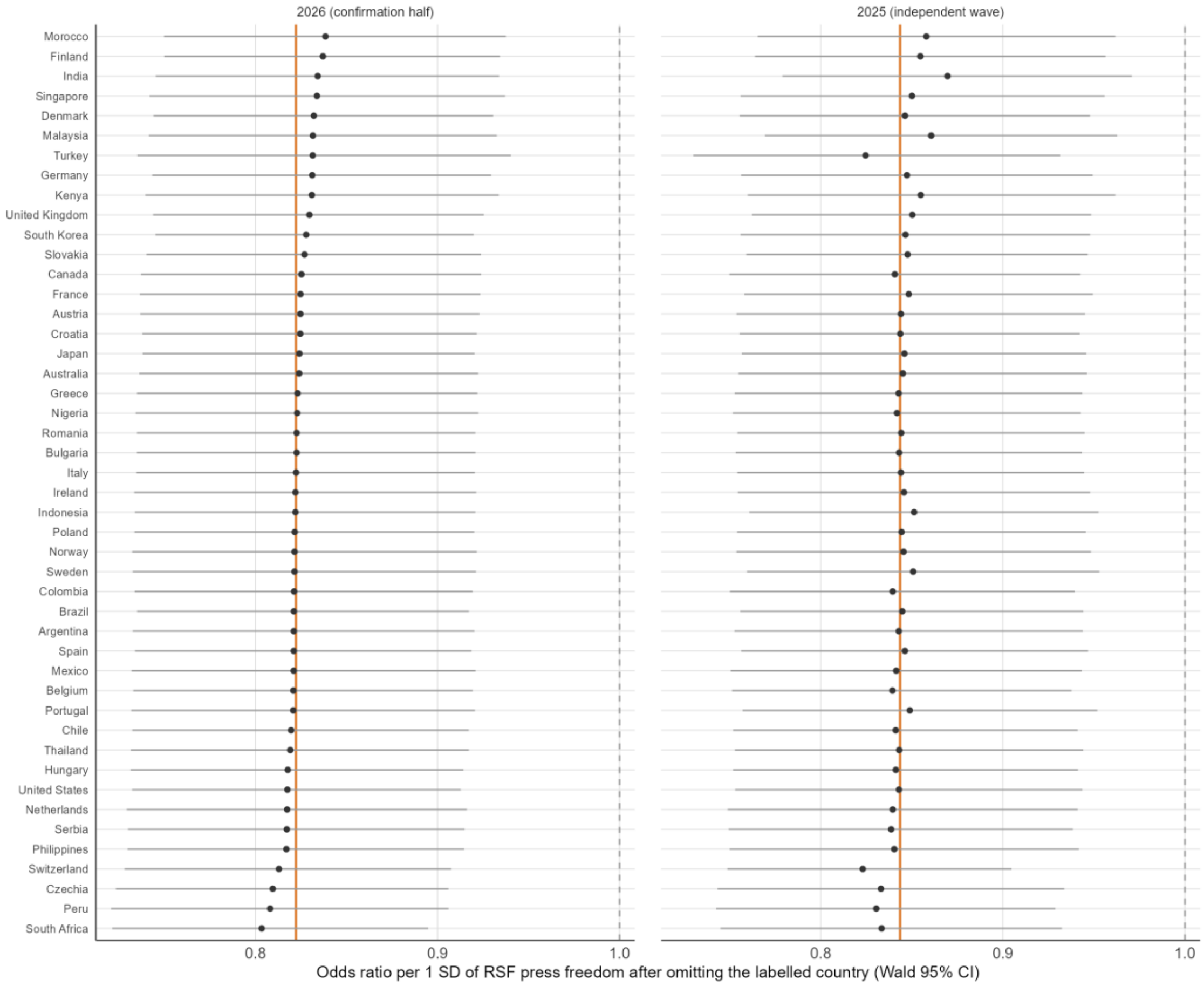

*Note.* The press-freedom odds ratio re-estimated once per country, each time omitting one country, with Wald 95% intervals; the red line in each panel is that wave's estimate with no country omitted and the dashed line marks $OR = 1$. Left, in the 2026 confirmation half the odds ratio spans 0.80 to 0.84 across the 46 omissions (0.82 with no country omitted). Right, in the 2025 full wave it spans 0.82 to 0.87 (0.84 with no country omitted). In neither wave does any single omission move the interval across $OR = 1$, so the primary result is not carried by any one country.

# Supplementary Information

## Contents

# Supplementary Note 1 – DNR data, sampling and weighting

**Survey and fieldwork.** The Digital News Report is commissioned annually by the Reuters Institute for the Study of Journalism and fielded by YouGov using an online questionnaire in respondents’ own languages. Both waves used here were fielded from the middle of January to the end of February of their respective years (Egan et al., 2026; Newman et al., 2025).

**Language-markets.** In seven countries the survey was fielded in two languages, and each language version is treated as a separate market. This gives 55 language-markets in 48 countries:

| Country | Language-markets |
| --- | --- |
| Belgium | Flemish, French |
| Switzerland | German, French |
| Canada | English, French |
| Malaysia | Malay, English |
| Kenya | English, Swahili |
| Philippines | English, Tagalog |
| India | English, Hindi |

Each pair is treated as two survey units, because the questionnaire, panel and fieldwork differ between them, while both units of a pair receive the same country-level predictor values. The Kenya-Swahili subsample is the smallest in the study.

**Quotas.** Samples are assembled using nationally representative quotas for age, gender and region in every market. Education quotas are applied in all markets except Kenya, Nigeria, Morocco, Peru and Thailand. Political quotas based on vote choice at the most recent national election are applied in 13 markets in the 2026 wave, including the United States, Australia and much of Western Europe, and in roughly a third of markets in the 2025 wave. Data in every market are then weighted to targets based on census or industry-accepted data (Egan et al., 2026).

**Sample characteristics.** First, the samples represent online populations. Online samples under-represent older and less affluent news users, so online news use is over-represented and offline use under-represented. The gap between the online and the national population is small in Northern and Western Europe, where internet penetration exceeds 95%, and large where penetration is lower (Egan et al., 2026). Because the study’s central comparison runs across countries that differ sharply on exactly this dimension, the press-freedom models fitted to all respondents adjust for country internet penetration, so the freedom gradient is estimated net of how much of the national population the online sample can reach. Two sets of registered models do not carry this control: the AI-readiness and GDP models, which omit it because of collinearity, and the models restricted to AI-news users (resigned versus confident delegation, and non-verification), which carry the individual controls only. Second, four markets are narrower still. In India, Kenya, Nigeria and South Africa the samples represent younger English-speakers rather than the national population, and fieldwork was restricted to ages 18 to 50 in Kenya and Nigeria (Egan et al., 2026). The survey was fielded in English in these markets. Even though respondents had the option of selecting Hindi in India and Swahili in Kenya, the majority selected English. These are among the highest-use markets, so leave-one-country-out refits accompany every primary test and no result that depends on a single market is treated as supported. Third, quotas equalize margins, not joint composition. Online news environments are more unequal than offline ones, with education a stronger stratifier online than offline (Kalogeropoulos et al., 2026). Individual education and income are therefore adjusted for in every model rather than left to the design weights.

**Use of the weights.** Design weights are used for descriptive prevalence estimates, where the target is a population quantity. Hypothesis tests are unweighted as the registered primary estimator, because the weights adjust on age, gender, region and education, all of which are already in the model as controls. A weighted refit is reported as a sensitivity check and its coefficients are close to the unweighted ones. For that refit the weight is normalized to mean 1 within each language-market. The three French-language subsamples (Belgium, Switzerland and Canada) carry no weight variable in the released file and are assigned a weight of 1 before normalization; together they are a small fraction of the pooled sample. The weighted fit emits a non-integer-successes warning from `glmer`, which is expected for non-integer weights in a binomial model and does not affect the point estimates.

## Supplementary Note 2 – Preregistration, hypotheses and decision rules

The confirmatory analysis was preregistered (https://aspredicted.org/mb5n9f.pdf) before the confirmation half was unsealed. The registration asks whether AI-news use is concentrated where the information environment is weaker, whether that pattern is specific to AI or part of a general shift toward non-institutional channels, and whether some users rely on AI news they distrust.

**Hypotheses and how each is tested.** All confirmatory tests are binomial generalized linear mixed models on the 2026 confirmation half, with the individual control block of Supplementary Note 4, Wald 95% confidence intervals and country-level predictors z-scored across the 48 countries. Models on the full sample have crossed country and language-market random intercepts; models restricted to AI-news users have a country random intercept only. Every country-level coefficient in the confirmatory models is accompanied by leave-one-country-out refits.

| Hypothesis | Registered prediction | Model and quantity of interest | Decision rule | Reported in |
| --- | --- | --- | --- | --- |

| Hypothesis | Registered prediction | Model and quantity of interest | Decision rule | Reported in |
| --- | --- | --- | --- | --- |
| H1 (compensation) | AI-news use is negatively associated with press freedom, net of individual composition and country development | AI-news use on RSF press freedom (2026 ed.), internet penetration and controls; quantity = press-freedom OR | Confirmed if and only if the 95% CI excludes OR = 1 in the negative direction. V-Dem freedom of expression (2025) is corroborating: reported with its CI, not gating. Single primary test; no multiplicity adjustment | Supp. Tables 4, 5; Extended Data Fig. 1; Supp. Fig. 1 |
| H1-discriminant (placebo panel) | Two-sided: is the press-freedom association specific to AI or general to non-institutional channels? | The H1 model refitted with AI-chatbot, social media and search engine news as outcomes, social media news use dropped from the controls | Fixed interpretation rule: AI-specific only if the association clears for AI news and is absent or attenuated for both social media and search engine news; comparable negative associations across channels are reported as general non-institutional substitution. Estimates are compared side by side; no cross-model test | Supp. Table 6 |
| H2 (development and supply) | Two-sided: the diffusion account predicts a positive association between AI-news use and AI readiness after adjustment | AI-news use on AI readiness and controls, without internet penetration; GDP per capita in a separate equivalence model, never entered jointly with readiness | Sign of the readiness OR after adjustment | Supp. Table 5; Supp. Fig. 1 |
| H3 | Two-sided: among AI-news users, does press freedom predict resigned (use and distrust) rather than confident (use and trust) delegation? | Users with non-neutral AI-news trust; resigned versus confident on press freedom and controls. Absolute trust cutpoint primary; within-country standardized and platform-relative codings as robustness | Two-sided 95% CI | Supp. Tables 12, 13 |
| H4 | Two-sided, conditional: among users in the markets where the item was fielded, where does non-verification (rarely or never clicking through to sources) concentrate? | Non-verification on press freedom, and separately on AI readiness, with controls; users in the 31 fielded markets | Two-sided 95% CI | Supp. Table 15 |

| Hypothesis | Registered prediction | Model and quantity of interest | Decision rule | Reported in |
| --- | --- | --- | --- | --- |
| H4-moderator | Two-sided: non-verification is moderated by the user’s trust in AI news | Non-verification on press freedom, AI-news trust (z) and controls; quantity = AI-news trust OR | Two-sided 95% CI | Supp. Table 14 |
| H5 | Two-sided: the association between AI-news trust and AI-news use varies with press freedom | AI-news use on press freedom × AI-news trust and controls; quantity = the interaction | Two-sided 95% CI | Supp. Table 17 |
| Secondary outcome | AI chatbots named as the main news source; predictions as for H1 and H2 | The H1 and H2 models with the main-source outcome | As for H1 and H2 | Supp. Table 5 |

H3, H4 and their companions are two-sided because their drafted directions reversed on the exploration half. Two further individual-level hypotheses, on perceived media capture and on whether non-verification is specific to AI, were demoted to exploratory analyses before registration. A specification-curve analysis for H1 and H2 was also registered (Supplementary Note 8).

**Registered terms and the terms used here.** The registration calls the primary outcome “reliance”; the manuscript calls the same measure weekly AI-news use. The registration’s “skeptical” delegation is called “resigned” delegation here, and the H1-discriminant test is the placebo panel of the registration (the source-discriminant test of the Methods and Results sections). Only the labels differ; the measures and models are those registered.

**Replication on the 2025 wave.** The registration states that the 2025 wave reruns the confirmatory tests with the index editions available before its fieldwork (RSF 2025, V-Dem 2024 [the 2024 country-year of V-Dem release v16]) and that, where a 2026 item has no identical 2025 counterpart, a declared construct-different analog is used, so that trust-based tests replicate conceptually rather than exactly (Supplementary Note 4). A test is counted as replicating if it has the same sign as in 2026 with a 95% CI excluding 1; for H1, the H1 decision rule is applied to the RSF 2025 edition. This criterion was written in the registration draft of 8 July 2026, before either held-out sample was opened, but it is not stated in the filed registration text.

**Prior-access disclosure.** The exploration half was analyzed extensively before registration, and its point estimates were known when the hypotheses were worded. The registration discloses this. The design consequences were: the confirmation half was sealed and hash-guarded, the 2025 wave was withheld entirely, and the specifications were frozen in a declarative model registry so that no specification could be altered in response to a confirmatory result.

**Deviations and post-unsealing decisions.** First, the registered exploratory analyses were run on the confirmation half for convenience; they are non-confirmatory and bear on no verdict. Second, the registration names a press-freedom index for H1 only. H3 and H4 are registered on press freedom without a named index, and the exploration pipeline had carried the V-Dem freedom-of-expression index (≤2024 country-year) into those models. After the confirmation half was unsealed and the V-Dem-based estimates were known, H3 and H4 were aligned to the H1 primary index, RSF press freedom (2026 edition), and both indices are reported. The choice matters for H4: under V-Dem the press-freedom interval excludes 1 (OR 1.24, 95% CI 1.00 to 1.53), under RSF it does not (OR 1.11, 95% CI 0.95 to 1.30). For H3 both indices give a positive association (RSF 1.28, 95% CI 1.14 to 1.43; V-Dem 1.19, 95% CI 1.04 to 1.36). Third, the registration asks for leave-one-country-out refits of every country-level coefficient; they were fitted for every coefficient in the confirmatory models but not for the robustness, sensitivity and diagnostic models. Apart from these points, no registered specification, control set, random-effects structure, index edition, coding rule or decision rule was changed after the confirmation half was unsealed. The weighted and Bayesian re-estimations that the registration lists among the robustness analyses were both run.

## Supplementary Note 3 – Split-sample integrity

The 2026 wave was split at the respondent level, stratified by language-market, with seed 20260708. The procedure sorts by a unique respondent identifier and applies a seeded permutation, so it is deterministic and reproducible; it reads only the identifier and the market variable, so no outcome or predictor information can enter the split. The result is an exploration half of 49,318 and a confirmation half of 49,285 respondents.

The assignment file and a manifest carrying its SHA-256 digest (`0a5aa8ae…e7bc60366de`) are included in the replication materials. At the head of the confirmatory pipeline a guard recomputes the digest, verifies that exactly 49,285 confirmation respondents load, and verifies that the intersection with the exploration identifiers is empty. The pipeline aborts if any check fails, and the exploration identifiers are removed from memory immediately afterwards.

Because the split is stratified by market, every language-market and every partially-fielded module appears in both halves, so module-coverage facts established on the exploration half hold on the confirmation half.

The 2025 wave was never split. It was left unopened until the 2026 confirmatory analysis was complete, then analyzed once in full.

## Supplementary Note 4 – Measurement instrument

**Matching rule.** Items were matched across waves and across files by their label text, never by variable number. Two concrete traps motivate this. Across waves, the source battery renumbers when options are inserted, so the AI item occupies different numbers in 2025 and 2026. Within a wave, single-market files and the all-markets file number the same battery differently, so the AI item can carry one number in a country file and another in the pooled file. Number-matching therefore substitutes items silently.

**Question stems, verbatim.** Taken from the published DNR 2026 questionnaire. The response-option labels are identical in the dataset metadata.

- *Last-week source battery (primary, main-source and social media outcomes):* “Which, if any, of the following have you used in the *last week* as a *source of news*? Please select all that apply.” The AI option reads “Generative AI chatbots to get news such as ChatGPT, Gemini, or Perplexity”; example brands are localized per market. Note that the dataset variable label is the abbreviated “AI chatbots”, not the option text presented to respondents.
- *Main source:* “You say you’ve used these sources of news in the *last week*, which would you say is your MAIN source of news?”
- *Online gateways (search outcome):* “Thinking about how you got news online (via computer, mobile or any device) *in the last week*, which were the ways in which you came across news stories? Please select all that apply.”
- *Trust battery:* “It is now possible to get online news in many different ways. With this in mind, please indicate your level of agreement with the following statements.”

**Outcomes.**

| Construct | Item | Coding |
| --- | --- | --- |
| AI-news use (primary) | “Generative AI chatbots to get news such as ChatGPT, Gemini, or Perplexity”, from the last-week source battery | 0 = not selected, 1 = selected |
| AI as main news source (secondary) | Main-source item, AI-chatbot option | 1 if AI chatbots selected, else 0 |
| Social media news (comparison channel) | “Social media”, same battery as the primary outcome | 0/1 |

| Construct | Item | Coding |
| --- | --- | --- |
| Search engine news (comparison channel) | “Used a search engine (e.g. Google, Bing) and typed in a keyword for the name of a particular website”; “… and typed in a keyword about a particular news story” | 1 if either selected |
| Non-verification | “You said earlier in the survey you have used an AI chatbot for news in the last week… How often, if at all, do you click through to the original sources that are sometimes linked to in the responses?” (1 = always … 5 = never; 977 = don’t know; 999 = I don’t typically see links to original sources) | 1 if 4-5, 0 if 1-3; 999 missing in coding A, 1 in coding B; 977 always missing |

**Terminology.** The preregistration calls the test on the two comparison-channel outcomes the *placebo panel*; the Methods and Results sections refer to the same registered test as the *source-discriminant test*. Both terms denote one test, and the registered interpretation rule is unchanged by the relabeling.

**Trust and typology.** “I think I can trust news in answers from AI chatbots most of the time” (1 = strongly disagree to 5 = strongly agree), asked of all respondents with no missingness. Trichotomized as distrust (1-2), neutral (3), trust (4-5) and crossed with AI-news use to give six cells:

| | Distrust (1-2) | Neutral (3) | Trust (4-5) |
| --- | --- | --- | --- |
| **Uses AI for news** | resigned delegator | ambivalent delegator | confident delegator |
| **Does not use AI for news** | distrustful avoider | neutral non-user | trusting non-user |

Only the two use-by-trust extremes carry the substantive interpretation in the main text; the remaining four cells are reported for completeness and to keep the neutral-trust group visible rather than folded into either pole.

*Why alternative codings.* A fixed cutpoint on a 1-to-5 scale can be crossed for reasons that have nothing to do with AI, such as a country-wide tendency to use the middle of response scales, or a general wariness of all digital intermediaries. Two preregistered alternatives address each in turn: trust z-scored within country, and trust minus the respondent’s mean across trust in social media, search and AI. The parallel platform-trust items use identical wording with the platform substituted. Agreement across the three codings, not the absolute coding alone, is what the main text treats as evidence.

**Controls.** Ten controls enter every model. They are age in years (centered at 45, expressed per decade, plus a quadratic term), gender, education on a ten-point scale z-scored within the analytic sample, and household income in three bands. Interest in news and interest in politics are both reverse-coded so that higher means more interested, with don’t-know set to missing. Ideology is left, center or right, with center as the reference. General news trust is “I think you can trust most news most of the time” (1-5), and social media news use comes from the source battery.

*Justification.* The set is not assembled ad hoc. It matches the individual-level covariates used in the closest cross-national comparator, Chan’s 26-country study of generative-AI use for fact-checking, which draws on the same DNR data and adjusts for age, gender, education, income, news trust, news use, political interest and ideology (Chan, 2026). Each block also carries its own justification. Age and education are strong individual correlates of digital news repertoires and of AI use, and the age gradient in AI-news use is steep enough that leaving it unadjusted would confound country comparisons with country age composition. Education and income are included because online news environments stratify on them more strongly than offline ones (Kalogeropoulos et al., 2026). General trust in news is included because trust in institutional news and the structure of the news environment move together across countries, and the association can invert under low press freedom (Fletcher et al., 2025); without adjustment, a freedom gradient could be a trust gradient. Social media news use is included because it is the main competing non-institutional channel; it is removed from the control set in the placebo panel, where it appears as an outcome.

**Analog measures for the 2025 wave.** Two 2026 items have no 2025 counterpart. AI-news trust is replaced by comfort with news made mostly by AI (reverse-coded so higher is more comfortable, don’t-know missing), which governs the delegation typology, the trust moderator and the trust-by-freedom interaction. The click-through item is replaced by a binary item on whether the respondent would use an AI chatbot to check whether something is true. The second substitution measures delegation *toward* AI where the 2026 item measures delegation *away from* sources, so it is a construct difference and the corresponding replication is reported as conceptual, not exact.

## Supplementary Note 5 – DNR module coverage and range restriction

Not every Digital News Report question module was fielded in every market, and the pattern of non-fielding is not random. Counts are for the 2026 wave.

| Module | Markets fielded | Markets not fielded |
| --- | --- | --- |
| AI-news use, trust, source battery, all controls | 55/55 | none |
| Click-through / non-verification | 31/55 | Bulgaria, Chile, Colombia, Croatia, Greece, Hungary, Indonesia, Kenya (English and Swahili), Malaysia (English and Malay), Mexico, Morocco, Nigeria, Peru, Philippines (English and Tagalog), Romania, Serbia, Singapore, Slovakia, Taiwan, Thailand, Turkey (24 markets) |
| Perceived undue influence over media | 29/55 | Argentina, Brazil, Bulgaria, Chile, Colombia, Greece, Hong Kong, Hungary, India (English and Hindi), Indonesia, Kenya (English and Swahili), Malaysia (English and Malay), Mexico, Morocco, Nigeria, Peru, Philippines (English and Tagalog), Singapore, South Africa, Taiwan, Thailand, Turkey (26 markets) |
| Delegation task battery | 51/55 | Chile, Kenya (English and Swahili), Nigeria (4 markets) |

The unfielded markets are disproportionately lower-freedom and lower-income, which is precisely the region of the country-level scale where AI-news use is highest. Every test resting on these modules is therefore range-restricted, and the restriction runs against detecting the study’s own headline gradient rather than manufacturing it. This is stated in the Methods rather than confined to this note.

## Supplementary Note 6 – Country-level measures and provenance

| Measure | Source | Editions used | Coverage |
|---|---|---|---|
| Press freedom | Reporters Without Borders, World Press Freedom Index | 2026 ed. (primary, 2026 wave), 2025 ed. (primary, 2025 wave), 2024 ed. (robustness) | 48/48 |
| Freedom of expression | V-Dem, via Our World in Data | v16 2025 (corroborating, 2026 wave), 2024 (2025 wave and robustness) | 48/48 |
| Broad political freedom | Freedom House, Freedom in the World | 2026 and 2025 eds. | 48/48 |
| AI preparedness | IMF AI Preparedness Index | 2023 | 47/48 (no Taiwan) |
| Government AI readiness | Oxford Insights Government AI Readiness Index | 2024 | 47/48 (no Hong Kong) |
| Internet use | World Bank World Development Indicators, IT.NET.USER.ZS | latest available | 47/48 (no Taiwan) |
| GDP per capita, PPP | World Bank, NY.GDP.PCAP.PP.KD | latest available | 47/48 (no Taiwan) |

All are z-scored across the 48 countries, so every country-level odds ratio is per standard deviation. One standard deviation is 16.9 points on the RSF 0-100 scale in the 2026 edition and 16.5 points in the 2025 edition, 0.196 on the V-Dem 0-1 scale, and 20.6 points on the Freedom House 0-100 scale. V-Dem values for both waves come from a single release (v16, 2026); the V-Dem years used in this Supplementary Information (2025, 2024, ≤2024) denote the country-year measured, not a separate edition.

**What the three freedom measures measure.** They differ in construct, not only in source. The RSF index is a composite of five equally weighted sub-indices covering the political, legal, economic, sociocultural and safety conditions under which journalism is practiced, so it captures the working conditions for journalism, including whether news organizations are economically viable and whether journalists are physically safe. The V-Dem index measures state repression of expression, including censorship, self-censorship, harassment of journalists and media bias, and contains no media-economics component. Freedom House Freedom in the World scores broad political rights and civil liberties, of which freedom of expression is one subcategory. Across our 48 countries the RSF and V-Dem indices correlate at $r = 0.79$, so they agree substantially but are not substitutes. Supplementary Table 3 gives the full correlation matrix of the country-level measures.

**AI readiness composite.** The IMF and Oxford indices each omit one unit in our sample, in opposite directions, and correlate at 0.90 across the 46 countries both cover. The composite is the mean of the available standardized scores, giving complete coverage. Two countries therefore enter on a single source rather than an average: Taiwan on Oxford only and Hong Kong on the IMF only. The standard deviation of a two-source average is 0.98 against 1.00 for a single standardized score, so rescaling would move those two units by about 0.02 SD, which is immaterial against the estimated association. This is disclosed rather than corrected. Refits on either source alone give odds ratios of 0.81 (95% CI 0.73 to 0.89, IMF only) and 0.83 (95% CI 0.75 to 0.93, Oxford only), against 0.82 for the composite.

**Excluded units.** Taiwan is absent from both World Bank series used here; it is not an ITU member and is not covered by the relevant World Bank aggregates, and alternative sources use a different price base and are not interchangeable. Hong Kong has complete missingness on the ideology control, which is an individual-level rather than a country-level exclusion. The primary model therefore estimates on 46 countries; the readiness model, which does not carry internet penetration, retains Taiwan and estimates on 47.

## Supplementary Note 7 – Estimation and computation

All models are binomial generalized linear mixed models fitted with `lme4::glmer` in R 4.6.1 (lme4 2.0.6). The optimizer is `nloptwrap`, with a `bobyqa` refit triggered by any convergence or singularity warning; the optimizer actually used and any warnings are recorded with each fit. Confidence intervals are Wald. $R^2$ is Nakagawa’s marginal and conditional, theoretical method. Predicted probabilities are evaluated at the mean of the model matrix with random effects at zero, with Wald bands.

## Supplementary Note 8 – Multiverse analyses

We report three specification multiverses (Supplementary Fig. 1). Each point in a curve is one binomial GLMM with the full individual control set and crossed country and language-market random intercepts; the curves vary only the choices listed below.

**H1 multiverse (preregistered).** The press-freedom association, varying the freedom measure and edition, the outcome definition and the weighting. In the 2026 confirmation half the grid is six measures and editions (RSF 2026 and 2024 editions, V-Dem 2025 and ≤2024 country-years, a composite of RSF and V-Dem, and Freedom House 2026) × three outcomes (weekly AI-news use, use of any named AI platform for news, and AI as main news source) × two weightings (unweighted and design-weighted), 36 specifications. All 36 have 95% intervals below 1 (median OR 0.80, range 0.72 to 0.87). In the 2025 wave the grid is three measures (RSF 2025 edition, V-Dem 2024 country-year, Freedom House 2025 edition) × two outcomes × two weightings, 12 specifications, all below 1 (median OR 0.84, range 0.79 to 0.89).

**H2 multiverse (preregistered).** The AI-readiness association, varying the readiness measure (the composite, the IMF AI Preparedness Index alone, and the Oxford Insights index alone), the outcome and the weighting, without internet penetration, as in the registered H2 model. In 2026 all 18 specifications have intervals below 1 (median OR 0.80, range 0.75 to 0.84); in 2025, 9 of 12 do (median OR 0.86, range 0.83 to 0.90).

**Adjustment multiverse (post hoc).** Added after the registered results were known, and not preregistered. It repeats the H2 grid cell for cell with the wave-matched RSF press-freedom index added to every specification, so readiness is estimated net of press freedom. With press freedom held constant, the readiness association attenuates toward 1: in 2026, 2 of 18 specifications have intervals below 1 (median OR 0.91, range 0.86 to 0.98), and in 2025 none of 12 do (median OR 0.99, range 0.97 to 1.01). Press freedom and readiness correlate at 0.58 across the 48 countries (Supplementary Table 3), so these joint models remain estimable; readiness and GDP per capita ($r = 0.88$) are never entered together.

**Why the 2025 grids are smaller.** The 2025 wave has no question on named AI platforms, so its outcome axis has two levels rather than three, and its analysis file carries one edition per freedom measure, so the edition axis is varied in the 2026 grid only. The preregistration also lists trust cutpoints as a multiverse axis; that axis applies to the delegation-type outcome, not to the binary AI-news-use outcome of H1 and H2, and is examined in Supplementary Table 13.

## Supplementary Note 9 – Disclosure of AI assistance

Claude (Opus 4.8 and 5.5) was used under author direction and review in constructing the analysis pipeline. All hypotheses, specifications, decision rules and index-edition choices derive from the human-authored design document and the preregistration, all of which predate the confirmatory analysis. Authors take full responsibility for the content.

# Supplementary Tables and Figures

## Supplementary Table 1

*AI-News Use by Language-Market, Raw and Age-Standardized, All 55 Markets, 2026 and 2025 Waves*

| Market | Country | 2026 Raw % | 2026 Age-std. % | 2025 Raw % | 2025 Age-std. % |
|---|---|---:|---:|---:|---:|
| Nigeria | Nigeria | 32.0% | 31.4% | 24.8% | 23.9% |
| Kenya - Swahili | Kenya | 27.0% | 27.1% | 17.1% | 15.7% |
| Kenya - English | Kenya | 25.8% | 26.7% | 20.4% | 20.0% |
| India - Hindi | India | 24.5% | 20.8% | 17.6% | 15.9% |
| India - English | India | 21.5% | 19.9% | 18.2% | 16.8% |
| South Africa | South Africa | 17.6% | 16.6% | 10.5% | 9.8% |
| Switzerland - French | Switzerland | 14.2% | 16.0% | 13.5% | 14.8% |
| Republic of Korea | South Korea | 13.8% | 14.6% | 7.2% | 7.9% |
| Morocco | Morocco | 14.7% | 13.8% | 10.1% | 9.1% |
| Turkey | Turkey | 14.2% | 13.6% | 8.1% | 7.4% |
| Greece | Greece | 12.4% | 13.1% | 6.3% | 7.2% |
| Hong Kong - Traditional Chinese | Hong Kong | 13.0% | 12.9% | 8.6% | 8.3% |
| Brazil | Brazil | 12.6% | 12.1% | 9.2% | 9.0% |
| Indonesia | Indonesia | 11.7% | 11.9% | 9.1% | 8.8% |
| Japan | Japan | 9.0% | 10.7% | 5.1% | 6.2% |
| Malaysia - English | Malaysia | 12.4% | 10.7% | 11.5% | 10.1% |
| Singapore | Singapore | 10.8% | 10.6% | 7.5% | 7.4% |
| Czech Republic | Czechia | 9.4% | 10.5% | 6.1% | 7.2% |
| Poland | Poland | 10.2% | 10.4% | 6.8% | 7.1% |
| Bulgaria | Bulgaria | 8.9% | 9.9% | 5.1% | 5.9% |
| Peru | Peru | 10.8% | 9.8% | 6.5% | 5.9% |
| Switzerland - German | Switzerland | 9.1% | 9.5% | 6.4% | 7.0% |
| Serbia | Serbia | 8.9% | 9.5% | 5.5% | 5.9% |
| Belgium - French | Belgium | 9.1% | 9.4% | 7.3% | 8.1% |
| Malaysia - Malay | Malaysia | 10.7% | 9.4% | 7.1% | 5.9% |
| Canada - English | Canada | 8.8% | 9.2% | 6.3% | 6.7% |
| Australia | Australia | 8.6% | 8.8% | 5.9% | 6.1% |
| Mexico | Mexico | 9.6% | 8.7% | 6.7% | 5.9% |
| Canada - French | Canada | 7.7% | 8.5% | 4.4% | 5.2% |
| Argentina | Argentina | 9.2% | 8.5% | 5.1% | 4.8% |
| Romania | Romania | 7.6% | 8.4% | 4.5% | 5.3% |
| Columbia | Colombia | 9.1% | 8.4% | 6.0% | 5.4% |
| Thailand | Thailand | 8.0% | 8.3% | 5.7% | 5.9% |
| Spain | Spain | 7.7% | 8.3% | 3.6% | 4.0% |
| Philippines - English | Philippines | 9.5% | 8.0% | 9.8% | 8.2% |
| Philippines - Tagalog | Philippines | 7.9% | 7.8% | 7.1% | 7.4% |

| Market | Country | 2026 Raw % | 2026 Age-std. % | 2025 Raw % | 2025 Age-std. % |
| --- | --- | --- | --- | --- | --- |
| Ireland | Ireland | 7.3% | 7.8% | 5.2% | 5.4% |
| Taiwan | Taiwan | 7.5% | 7.7% | 5.7% | 6.0% |
| Portugal | Portugal | 6.8% | 7.7% | 4.0% | 4.5% |
| Norway | Norway | 7.2% | 7.5% | 4.5% | 5.0% |
| Sweden | Sweden | 6.7% | 7.3% | 4.2% | 4.8% |
| Netherlands | Netherlands | 6.6% | 7.1% | 4.7% | 5.2% |
| Italy | Italy | 6.2% | 7.0% | 4.4% | 5.2% |
| Chile | Chile | 6.9% | 6.9% | 3.7% | 3.8% |
| Austria | Austria | 6.2% | 6.9% | 5.3% | 6.0% |
| US | United States | 6.4% | 6.8% | 6.8% | 7.3% |
| Slovakia | Slovakia | 6.1% | 6.6% | 3.6% | 4.2% |
| France | France | 5.4% | 6.0% | 3.8% | 4.3% |
| Belgium - Flemish | Belgium | 5.4% | 5.8% | 3.5% | 3.7% |
| Denmark | Denmark | 5.2% | 5.6% | 4.3% | 4.7% |
| Croatia | Croatia | 5.1% | 5.6% | 3.0% | 3.5% |
| Germany | Germany | 5.0% | 5.5% | 4.3% | 5.0% |
| Hungary | Hungary | 5.1% | 5.4% | 4.4% | 4.7% |
| Finland | Finland | 4.8% | 5.3% | 2.9% | 3.8% |
| UK | United Kingdom | 3.8% | 4.1% | 2.7% | 3.0% |

*Note.* Design-weighted, ordered by the 2026 age-standardized share. Standardization is direct, to each wave’s pooled age distribution. In 2026 raw and age-standardized shares correlate at $r = 0.99$ and almost no market shifts more than two rank positions, so the ordering is not an age-composition artifact; the 2025 columns show the same pattern. Two markets carry small subsamples and their positions should not be read as precise: Kenya-Swahili ($n = 53$) and India-Hindi ($n = 227$).

## Supplementary Table 2

*Sample Composition by Demographic Group, Both Waves, With Weekly AI-News Use and AI as Main News Source in Each Group*

| Dimension | Group | 2026 n | 2026 weekly | 2026 main-source | 2025 n | 2025 weekly | 2025 main-source |
|---|---|---|---|---|---|---|---|
| Age band | 18-24 | 11,167 | 17.2% | 3.33% | 10,648 | 14.9% | 2.50% |
| Age band | 25-34 | 17,125 | 15.1% | 2.24% | 17,071 | 10.7% | 1.56% |
| Age band | 35-44 | 18,026 | 11.3% | 1.43% | 17,844 | 7.5% | 1.08% |
| Age band | 45-54 | 16,931 | 8.0% | 0.93% | 17,030 | 5.0% | 0.65% |
| Age band | 55-64 | 20,067 | 6.3% | 0.64% | 21,142 | 3.5% | 0.32% |
| Age band | 65+ | 15,287 | 3.4% | 0.32% | 14,308 | 1.9% | 0.15% |
| Education | High (ISCED 6-8) | 30,173 | 13.2% | 1.17% | 29,929 | 9.7% | 0.87% |
| Education | Low (ISCED 0-2) | 17,587 | 7.5% | 1.72% | 18,671 | 5.5% | 1.33% |
| Education | Mid (ISCED 3-5) | 50,843 | 9.0% | 1.35% | 49,443 | 5.9% | 0.87% |
| Gender | Female | 50,955 | 9.0% | 1.30% | 50,839 | 5.9% | 0.80% |
| Gender | Male | 47,648 | 10.8% | 1.46% | 47,204 | 7.9% | 1.14% |
| Household income | High | 26,699 | 12.7% | 1.09% | 25,423 | 9.1% | 0.83% |
| Household income | Low | 21,458 | 8.9% | 2.04% | 22,337 | 6.3% | 1.35% |
| Household income | Medium | 36,656 | 9.8% | 1.27% | 37,139 | 6.8% | 0.91% |

*Note.* Design-weighted percentages. AI as main news source is reported by group but not by country, because 73 of 96 country-wave cells hold fewer than 30 respondents naming AI as their main source.

## Supplementary Table 3

*Correlations Among the Country-Level Measures, 48 Countries*

| Measure | RSF 2026 | RSF 2025 | V-Dem 2025 | V-Dem ≤2024 | Freedom House 2026 | Freedom House 2025 | AI readiness | log GDP pc (PPP) | Internet penetration |
|---|---|---|---|---|---|---|---|---|---|
| RSF 2026 | 1 | | | | | | | | |
| RSF 2025 | 0.99 | 1 | | | | | | | |
| V-Dem 2025 | 0.79 | 0.77 | 1 | | | | | | |

| Measure | RSF 2026 | RSF 2025 | V-Dem 2025 | V-Dem ≤2024 | Freedom House 2026 | Freedom House 2025 | AI readiness | log GDP pc (PPP) | Internet penetration |
|---|---:|---:|---:|---:|---:|---:|---:|---:|---:|
| V-Dem ≤2024 | 0.77 | 0.76 | 0.98 | 1 | | | | | |
| Freedom House 2026 | 0.85 | 0.86 | 0.79 | 0.79 | 1 | | | | |
| Freedom House 2025 | 0.84 | 0.85 | 0.79 | 0.79 | 1.00 | 1 | | | |
| AI readiness | 0.58 | 0.60 | 0.27 | 0.26 | 0.58 | 0.57 | 1 | | |
| log GDP pc (PPP) | 0.60 | 0.62 | 0.22 | 0.20 | 0.59 | 0.58 | 0.88 | 1 | |
| Internet penetration | 0.48 | 0.51 | 0.09 | 0.06 | 0.45 | 0.44 | 0.70 | 0.79 | 1 |

*Note.* Pearson correlations across countries for every country-level measure used in the analysis, in both waves’ editions: press freedom (RSF 2026 and 2025 editions), freedom of expression (V-Dem v16, 2025 and ≤2024 country-years), broad political freedom (Freedom House 2026 and 2025), AI readiness (composite of the IMF AI Preparedness Index and the Oxford Insights Government AI Readiness Index), log GDP per capita at purchasing-power parity, and internet penetration (ITU internet-use share). $n = 48$ for every pair except those involving GDP per capita or internet penetration, which are unavailable for Taiwan ($n = 47$). Descriptive.

## Supplementary Table 4

*Registered Primary Model: AI-News Use on Press Freedom, 2026 Confirmation Half*

| Predictor | OR | 95% CI | p |
|---|---:|:---:|---:|
| Intercept | 0.01 | [0.01, 0.01] | < 1e-16 |
| RSF press freedom (2026 ed.) † | 0.82 | [0.74, 0.92] | 0.00058 |
| Internet penetration | 0.91 | [0.82, 1.02] | 0.10138 |
| Age (per 10 yrs, centered at 45) | 0.72 | [0.70, 0.74] | < 1e-16 |
| Age squared | 0.98 | [0.96, 0.99] | 0.00414 |
| Female | 0.99 | [0.92, 1.07] | 0.81074 |
| Education (z) | 1.09 | [1.05, 1.13] | 1.4e-05 |
| Income: Medium (ref = Low) | 1.00 | [0.90, 1.10] | 0.93078 |
| Income: High (ref = Low) | 1.21 | [1.09, 1.34] | 0.00050 |
| News interest | 1.17 | [1.11, 1.24] | 2.5e-09 |
| Political interest | 1.36 | [1.30, 1.43] | < 1e-16 |
| Ideology: Left (ref = Center) | 0.90 | [0.82, 0.99] | 0.03254 |
| Ideology: Right (ref = Center) | 1.06 | [0.97, 1.16] | 0.22070 |
| General news trust | 1.06 | [1.03, 1.10] | 0.00045 |
| Social media news use | 2.04 | [1.88, 2.21] | < 1e-16 |
| *Model statistics* | | | |
| Var(market) random intercept | 0.000 | | |
| Var(country) random intercept | 0.088 | | |
| SD(market) random intercept | 0.000 | | |
| SD(country) random intercept | 0.297 | | |
| ICC country | 0.026 | | |
| ICC market | 0.000 | | |
| Marginal $R^2$ (fixed) | 0.218 | | |
| Conditional $R^2$ (fixed + random) | 0.238 | | |
| N (observations) | 33,702 | | |
| N countries | 46 | | |
| N markets | 53 | | |
| AIC | 20949.4 | | |
| Deviance (-2LL) | 20915.4 | | |
| log-likelihood | -10457.7 | | |

*Note.* Binomial GLMM with crossed country and language-market random intercepts, Wald 95% confidence intervals. Odds ratios for country-level predictors are per one standard deviation across the 48 countries. $R^2$ is Nakagawa (theoretical). † marks the preregistered quantity of interest. The model is fitted on 46 of the 48 countries (53 of the 55 language-markets): Hong Kong is excluded because the political ideology item was not available for its respondents, and

Taiwan is excluded because it has no internet-penetration value (it is not covered by the World Bank series used for that control).

**Supplementary Table 5**

*Country-Level Macro Predictors, One Row per Model (Focal Country-Level Predictor Only; Individual Controls Omitted), With Per-Model Statistics*

| Country-level measure | Outcome | Wave | OR per 1 SD [95% CI] | N | N countries | Marg. $R^2$ | Cond. $R^2$ |
|---|---|---|---|---|---|---|---|
| RSF press freedom | Weekly AI-news use | 2026 | 0.82 [0.74–0.92] | 33,702 | 46 | 0.218 | 0.238 |
| V-Dem freedom of expression | Weekly AI-news use | 2026 | 0.87 [0.78–0.96] | 33,702 | 46 | 0.215 | 0.238 |
| Freedom House | Weekly AI-news use | 2026 | 0.84 [0.75–0.94] | 33,702 | 46 | 0.219 | 0.240 |
| AI readiness | Weekly AI-news use | 2026 | 0.82 [0.74–0.91] | 34,519 | 47 | 0.208 | 0.234 |
| GDP per capita (log, PPP) | Weekly AI-news use | 2026 | 0.81 [0.73–0.89] | 33,702 | 46 | 0.213 | 0.237 |
| RSF press freedom | AI as main news source | 2026 | 0.74 [0.63–0.86] | 33,702 | 46 | 0.249 | 0.270 |
| V-Dem freedom of expression | AI as main news source | 2026 | 0.81 [0.70–0.93] | 33,702 | 46 | 0.243 | 0.270 |
| Freedom House | AI as main news source | 2026 | 0.78 [0.66–0.91] | 33,702 | 46 | 0.245 | 0.272 |
| AI readiness | AI as main news source | 2026 | 0.80 [0.69–0.92] | 34,519 | 47 | 0.234 | 0.265 |
| GDP per capita (log, PPP) | AI as main news source | 2026 | 0.81 [0.70–0.93] | 33,702 | 46 | 0.243 | 0.275 |
| RSF press freedom | Weekly AI-news use | 2025 | 0.84 [0.75–0.94] | 67,228 | 46 | 0.238 | 0.259 |
| V-Dem freedom of expression | Weekly AI-news use | 2025 | 0.89 [0.80–0.98] | 67,228 | 46 | 0.236 | 0.259 |
| Freedom House | Weekly AI-news use | 2025 | 0.87 [0.78–0.97] | 67,228 | 46 | 0.239 | 0.261 |
| AI readiness | Weekly AI-news use | 2025 | 0.86 [0.78–0.95] | 68,931 | 47 | 0.222 | 0.249 |
| GDP per capita (log, PPP) | Weekly AI-news use | 2025 | 0.83 [0.75–0.91] | 67,228 | 46 | 0.233 | 0.257 |
| RSF press freedom | AI as main news source | 2025 | 0.79 [0.68–0.92] | 67,228 | 46 | 0.330 | 0.350 |
| V-Dem freedom of expression | AI as main news source | 2025 | 0.83 [0.73–0.95] | 67,228 | 46 | 0.328 | 0.350 |
| Freedom House | AI as main news source | 2025 | 0.82 [0.71–0.95] | 67,228 | 46 | 0.328 | 0.350 |
| AI readiness | AI as main news source | 2025 | 0.86 [0.76–0.99] | 68,931 | 47 | 0.330 | 0.357 |
| GDP per capita (log, PPP) | AI as main news source | 2025 | 0.84 [0.74–0.95] | 67,228 | 46 | 0.325 | 0.350 |

*Note.* Each row is one unweighted binomial GLMM with crossed country and language-market random intercepts, in which a single country-level measure is entered with the same individual control block: age in decades (centered at 45) and its square, gender, education (z-scored), household income (low, medium, high; low as reference), interest in news, interest in politics, political ideology

(left, center, right; center as reference), general trust in news, and social media news use. Internet penetration is included as a further country-level control in the twelve press-freedom and expression models (RSF, V-Dem, Freedom House) and is not included in the eight development models (AI readiness, GDP per capita), following the registered H2 specification, because internet penetration, AI readiness and GDP per capita index the same development dimension. Only the focal coefficient is shown. Odds ratio per 1 SD of the measure across the 48 countries, with 95% CI. N, number of countries, and Nakagawa marginal and conditional $R^2$ are reported per model. Twenty models: five measures × two outcomes × two waves. On weekly AI-news use, RSF press freedom and AI readiness are the registered tests, V-Dem is the corroborating freedom measure, GDP per capita is the equivalence check for AI readiness, and Freedom House is a disclosed robustness measure. On AI as main news source, RSF press freedom and AI readiness are the registered secondary-outcome tests, and the V-Dem, Freedom House and GDP rows are post hoc extensions. Same focal estimates as Figure 3.

## Supplementary Table 6

*Placebo Panel (Source-Discriminant Test), Both Waves*

*Both waves in one table: 2026 = confirmation half (RSF 2026 ed.), 2025 = full wave (RSF 2025 ed.).*

| Predictor | 2026 AI-chatbot news | 2026 Social media news | 2026 Search engine news | 2025 AI-chatbot news | 2025 Social media news | 2025 Search engine news |
| --- | --- | --- | --- | --- | --- | --- |
| Intercept | 0.02 [0.01, 0.02] | 0.63 [0.54, 0.74] | 0.25 [0.21, 0.29] | 0.01 [0.01, 0.01] | 0.50 [0.44, 0.58] | 0.29 [0.25, 0.32] |
| RSF press freedom (wave-matched ed.) † | 0.79 [0.71, 0.89] | 0.76 [0.67, 0.87] | 0.85 [0.76, 0.95] | 0.82 [0.73, 0.91] | 0.75 [0.65, 0.87] | 0.81 [0.72, 0.91] |
| Internet penetration | 0.91 [0.82, 1.01] | 0.96 [0.84, 1.09] | 0.93 [0.83, 1.03] | 0.92 [0.83, 1.02] | 0.98 [0.85, 1.12] | 1.01 [0.91, 1.12] |
| Age (per 10 yrs, centered at 45) | 0.70 [0.69, 0.72] | 0.84 [0.82, 0.85] | 0.89 [0.88, 0.91] | 0.64 [0.62, 0.65] | 0.87 [0.86, 0.88] | 0.90 [0.89, 0.91] |
| Age squared | 0.98 [0.96, 0.99] | 1.00 [0.99, 1.01] | 0.99 [0.98, 0.99] | 0.99 [0.98, 1.01] | 0.99 [0.98, 0.99] | 0.99 [0.99, 1.00] |

| Predictor | 2026 AI-chatbot news | 2026 Social media news | 2026 Search engine news | 2025 AI-chatbot news | 2025 Social media news | 2025 Search engine news |
| --- | --- | --- | --- | --- | --- | --- |
| Female | 0.99 [0.92, 1.07] | 1.06 [1.01, 1.11] | 0.96 [0.91, 1.00] | 0.88 [0.83, 0.93] | 1.13 [1.09, 1.17] | 0.95 [0.92, 0.98] |
| Education (z) | 1.10 [1.06, 1.14] | 1.04 [1.02, 1.07] | 1.07 [1.05, 1.10] | 1.16 [1.12, 1.20] | 1.10 [1.08, 1.12] | 1.08 [1.06, 1.10] |
| Income: Medium (ref = Low) | 1.03 [0.94, 1.14] | 1.18 [1.11, 1.25] | 1.16 [1.09, 1.23] | 1.11 [1.03, 1.21] | 1.15 [1.10, 1.20] | 1.14 [1.10, 1.19] |
| Income: High (ref = Low) | 1.25 [1.13, 1.39] | 1.18 [1.10, 1.26] | 1.18 [1.10, 1.26] | 1.37 [1.25, 1.49] | 1.15 [1.09, 1.20] | 1.15 [1.10, 1.20] |
| News interest | 1.19 [1.13, 1.25] | 1.11 [1.08, 1.15] | 1.22 [1.19, 1.26] | 1.24 [1.19, 1.30] | 1.12 [1.10, 1.15] | 1.20 [1.17, 1.22] |
| Political interest | 1.37 [1.31, 1.43] | 1.10 [1.07, 1.13] | 1.16 [1.13, 1.19] | 1.30 [1.25, 1.34] | 1.12 [1.10, 1.14] | 1.14 [1.12, 1.17] |
| Ideology: Left (ref = Center) | 0.90 [0.82, 0.99] | 0.98 [0.92, 1.04] | 0.93 [0.87, 0.99] | 0.93 [0.87, 1.01] | 0.96 [0.92, 1.01] | 0.91 [0.88, 0.95] |
| Ideology: Right (ref = Center) | 1.08 [0.99, 1.19] | 1.15 [1.08, 1.22] | 0.93 [0.88, 0.99] | 0.95 [0.88, 1.03] | 1.22 [1.17, 1.27] | 0.92 [0.89, 0.96] |
| General news trust | 1.06 [1.03, 1.10] | 0.96 [0.94, 0.98] | 1.04 [1.02, 1.07] | 1.03 [1.00, 1.06] | 0.97 [0.95, 0.98] | 1.05 [1.04, 1.07] |
| *Model statistics* | | | | | | |
| N (observations) | 33,702 | 33,702 | 33,702 | 67,228 | 67,228 | 67,228 |
| N countries | 46 | 46 | 46 | 46 | 46 | 46 |
| N markets | 53 | 53 | 53 | 53 | 53 | 53 |
| Marginal $R^2$ (fixed) | 0.188 | 0.069 | 0.065 | 0.222 | 0.066 | 0.054 |
| Conditional $R^2$ (fixed + random) | 0.208 | 0.106 | 0.094 | 0.243 | 0.111 | 0.084 |
| ICC country | 0.024 | 0.033 | 0.010 | 0.008 | 0.026 | 0.005 |
| ICC market | 0.001 | 0.008 | 0.021 | 0.019 | 0.022 | 0.026 |
| AIC | 21263.8 | 43503.9 | 44436.3 | 32717.2 | 86833.8 | 88968.1 |
| log-likelihood | -10615.9 | -21735.9 | -22202.2 | -16342.6 | -43400.9 | -44468.1 |

*Note.* Press-freedom association with each non-institutional channel: the H1 right-hand side refit unchanged (dropping the own-channel social media control) with the outcome swapped to AI-chatbot news, social media news, and search engine news. OR per 1 SD of RSF press freedom (wave-matched edition); below 1 means the channel is used more where the press is less free. Confirmatory, with the preregistered interpretation.

*Why the AI-chatbot OR differs from the H1 result.* The AI-chatbot column here is not the registered H1 model. H1 (Supplementary Table 4) includes social media news use as a control; the placebo panel does not, because social media news is itself one of the panel’s outcomes and a channel cannot sit on both sides of the comparison, so all three panel models share a right-hand side without it. Everything else is identical: same sample (2026 confirmation half, $N = 33,702$; 2025 full wave, $N = 67,228$), same covariates and random effects. Without that control the AI-chatbot OR is 0.79 [0.71, 0.89] in 2026 against the H1 0.82 [0.74, 0.92], and 0.82 [0.73, 0.91] in 2025 against 0.84 [0.75, 0.94]. The H1 values are the registered estimates.

Every predictor is shown as a row with its OR [95% CI]; the press-freedom row (†) is the focal quantity. All six models clear negative on press freedom (the interval lies entirely below 1 in every column).

## Supplementary Table 7

*Weekly Use of Every News Channel, Both Full Waves, Design-Weighted*

| Channel | Class | 2026 n (users) | 2026 weighted % | 2025 n (users) | 2025 weighted % |
| --- | --- | ---: | ---: | ---: | ---: |
| Social media | Non-institutional | 53,122 | 53.7 | 50,162 | 51.0 |
| Search engines | Non-institutional | 44,185 | 44.4 | 44,917 | 45.5 |
| TV news bulletins | Institutional | 39,900 | 40.1 | 41,268 | 41.5 |
| 24-hour news TV | Institutional | 27,599 | 27.6 | 28,987 | 28.9 |
| TV/radio websites/apps | Institutional | 27,126 | 27.1 | 27,772 | 27.9 |
| Newspaper websites/apps | Institutional | 27,348 | 27.1 | 28,071 | 28.0 |
| Radio news | Institutional | 21,283 | 21.2 | 22,320 | 22.4 |
| Printed newspapers | Institutional | 14,087 | 14.0 | 15,511 | 15.5 |
| News magazine websites/apps | Institutional | 11,054 | 10.9 | 11,135 | 11.2 |
| AI chatbots | Non-institutional | 9,757 | 9.8 | 6,674 | 6.9 |
| Printed magazines | Institutional | 4,917 | 4.9 | 5,349 | 5.4 |

*Note.* Search engines come from a different question (the ways respondents came across news online) from the other channels (sources used in the last week). Creators/influencers, podcasts and the residual “other news outlet websites/apps” option are not shown; the institutional set is the eight channels listed. Weighted % is the design-weighted share of all respondents in the wave who used the channel; the n column is the unweighted number of respondents who used each channel. 2026 N = 98,603; 2025 N = 98,043. Descriptive; post hoc.

## Supplementary Table 8

*Press Freedom and the Use of Each News Channel, Both Full Waves: One Multilevel Logistic Model per Channel With an Identical Right-Hand Side*

| Outcome | 2026 OR | 2026 95% CI | 2025 OR | 2025 95% CI |
| --- | --- | --- | --- | --- |
| AI chatbots | 0.82 | [0.73, 0.91] | 0.82 | [0.73, 0.91] |
| Social media | 0.75 | [0.66, 0.86] | 0.75 | [0.65, 0.87] |
| Search engines* | 0.85 | [0.76, 0.94] | 0.81 | [0.72, 0.91] |
| TV news bulletins | 1.24 | [1.08, 1.41] | 1.25 | [1.10, 1.43] |
| 24-hour news TV | 0.90 | [0.71, 1.13] | 0.88 | [0.70, 1.11] |
| Radio news | 1.37 | [1.18, 1.60] | 1.39 | [1.21, 1.61] |
| Printed newspapers | 0.98 | [0.82, 1.16] | 1.00 | [0.84, 1.18] |

| Outcome | 2026 OR | 2026 95% CI | 2025 OR | 2025 95% CI |
| --- | --- | --- | --- | --- |
| Printed magazines | 0.94 | [0.82, 1.08] | 0.95 | [0.84, 1.08] |
| Newspaper websites/apps | 1.29 | [1.07, 1.55] | 1.33 | [1.10, 1.61] |
| News magazine websites/apps | 0.97 | [0.83, 1.12] | 0.99 | [0.86, 1.13] |
| TV/radio websites/apps | 1.11 | [0.97, 1.27] | 1.13 | [0.98, 1.30] |
| Any institutional (any of 8) | 1.39 | [1.21, 1.60] | 1.45 | [1.27, 1.66] |

*Note.* OR per 1 SD of RSF press freedom (wave-matched edition); below 1 means the channel is used more where the press is less free. The final row is the composite “any institutional” outcome, 1 if the respondent used any of the eight institutional channels listed above it; the AI-chatbots row is the reference fit. Models are unweighted; N is the complete-case count, constant across channels (2026 N = 67,460; 2025 N = 67,228). *Search engines come from a different question from the other channels. Post hoc, exploratory.

## Supplementary Table 9

*Institutional News Repertoire Breadth by AI-News Use and Press Freedom, Both Full Waves: Grouped-Binomial Model With the AI Use × Press Freedom Interaction as the Quantity of Interest*

| Predictor | 2026 OR | 2026 95% CI | 2025 OR | 2025 95% CI |
| --- | --- | --- | --- | --- |
| Intercept | 0.03 | [0.03, 0.03] | 0.04 | [0.04, 0.04] |
| Uses AI for news | 1.58 | [1.55, 1.62] | 1.58 | [1.54, 1.62] |
| RSF press freedom (wave-matched ed.) | 1.14 | [1.07, 1.21] | 1.15 | [1.09, 1.21] |
| AI use × press freedom † | 0.89 | [0.87, 0.91] | 0.86 | [0.84, 0.87] |
| Internet penetration | 0.94 | [0.89, 1.00] | 0.91 | [0.87, 0.96] |
| Age (per 10 yrs, centered at 45) | 1.10 | [1.09, 1.10] | 1.09 | [1.09, 1.10] |
| Age squared | 1.00 | [0.99, 1.00] | 1.00 | [1.00, 1.00] |
| Female | 0.92 | [0.91, 0.94] | 0.95 | [0.94, 0.96] |
| Education (z) | 1.09 | [1.08, 1.10] | 1.11 | [1.10, 1.11] |
| Income: Medium (ref = Low) | 1.17 | [1.15, 1.19] | 1.16 | [1.14, 1.18] |
| Income: High (ref = Low) | 1.33 | [1.30, 1.36] | 1.32 | [1.30, 1.35] |
| News interest | 1.37 | [1.36, 1.39] | 1.36 | [1.34, 1.37] |
| Political interest | 1.17 | [1.16, 1.18] | 1.16 | [1.15, 1.17] |
| Ideology: Left (ref = Center) | 0.93 | [0.91, 0.95] | 0.93 | [0.92, 0.95] |
| Ideology: Right (ref = Center) | 0.92 | [0.90, 0.93] | 0.92 | [0.91, 0.94] |
| General news trust | 1.15 | [1.14, 1.16] | 1.12 | [1.11, 1.13] |
| *Model statistics* | | | | |
| Var(market) random intercept | 0.013 | | 0.008 | |
| Var(country) random intercept | 0.016 | | 0.016 | |

| Predictor | 2026 OR | 2026 95% CI | 2025 OR | 2025 95% CI |
| --- | --- | --- | --- | --- |
| SD(market) random intercept | 0.114 | | 0.087 | |
| SD(country) random intercept | 0.127 | | 0.125 | |
| ICC country | 0.005 | | 0.005 | |
| ICC market | 0.004 | | 0.002 | |
| Marginal $R^2$ (fixed) | 0.101 | | 0.093 | |
| Conditional $R^2$ (fixed + random) | 0.109 | | 0.099 | |
| N (observations) | 67,460 | | 67,228 | |
| N countries | 46 | | 46 | |
| N markets | 53 | | 53 | |
| AIC | 227528.8 | | 230468.9 | |
| Deviance (-2LL) | 227492.8 | | 230432.9 | |
| log-likelihood | -113746.4 | | -115216.4 | |

*Note.* One grouped-binomial model per wave, shown in full: every predictor and the model statistics. Each respondent contributes 8 channel opportunities, the eight institutional channels of Supplementary Table 8. The right-hand side is AI-news use, RSF press freedom (wave-matched edition) and their interaction, internet penetration, and the individual control block without social media news use, because a news channel cannot also be a control in a model of channel use. Crossed country and language-market random intercepts; unweighted. † marks the quantity of interest. Post hoc, exploratory.

**Supplementary Table 10**

*Share of AI-News Users Endorsing Each Chatbot Task, 2026 Wave, in the 45 Countries Where the Task Battery Was Fielded*

| Task | Group | n (users) | Weighted % |
| --- | --- | --- | --- |
| Follow-up question about a story | comprehension | 3,546 | 41.8 |
| Give me the latest news | acquisition | 2,944 | 34.7 |
| Summarize a news story | acquisition | 2,907 | 34.0 |
| Find or evaluate a news source | source_evaluation | 2,765 | 32.6 |
| Make a story easier to understand | comprehension | 2,515 | 29.7 |
| How the news media works | media_knowledge | 1,916 | 22.6 |
| Turn text into audio/video | comprehension | 1,763 | 20.8 |
| Don’t know | excluded | 841 | 10.1 |
| Other | excluded | 200 | 2.4 |

*Note.* Percentages are design-weighted. The n column is the unweighted number of users who endorsed each task, out of 8,451 AI-news users with a valid response to the task battery;

respondents could endorse more than one task. The 2025 wave did not field the task battery. Descriptive; post hoc.

**Supplementary Table 11**

*Press Freedom and Each Chatbot Task: Seven Single-Item Models, One per Task, OR per 1 SD of Press Freedom, Without Holding Task Count Constant*

| Outcome | N | OR | 95% CI | p | p (BH) | Direction |
|---|---|---|---|---|---|---|
| Summarize a news story | 6,326 | 0.86 | [0.76, 0.97] | 0.017 | 0.03903 | negative |
| Follow-up question about a story | 6,326 | 0.92 | [0.85, 1.00] | 0.047 | 0.05490 | negative |
| Find or evaluate a news source | 6,326 | 0.83 | [0.75, 0.91] | 8e-05 | 0.00056 | negative |
| How the news media works | 6,326 | 0.82 | [0.71, 0.95] | 0.009 | 0.03145 | negative |
| Give me the latest news | 6,326 | 0.89 | [0.80, 1.00] | 0.042 | 0.05490 | negative |
| Turn text into audio/video | 6,326 | 0.84 | [0.73, 0.98] | 0.024 | 0.04124 | negative |
| Make a story easier to understand | 6,326 | 0.88 | [0.77, 1.01] | 0.068 | 0.06849 | null |

*Note.* Models are unweighted and fitted to AI-news users in the 45 countries where the task battery was fielded; N is the complete-case count per model, and `p (BH)` applies the Benjamini-Hochberg correction across the seven tasks. Post hoc, exploratory.

## Supplementary Table 12

*Full Registered H3 Model: Odds of Resigned (vs Confident) Delegation Among Users With Non-Neutral Trust, on RSF Press Freedom (2026 Ed.), With a Country-Only Random Intercept*

| Predictor | OR | 95% CI | p |
| --- | ---: | :---: | ---: |
| Intercept | 16.82 | [9.90, 28.57] | < 1e-16 |
| RSF press freedom (2026 ed.) † | 1.28 | [1.14, 1.43] | 2.5e-05 |
| Age (per 10 yrs, centered at 45) | 0.94 | [0.88, 1.01] | 0.0953 |
| Age squared | 1.05 | [1.00, 1.09] | 0.0326 |
| Female | 1.09 | [0.90, 1.31] | 0.3904 |
| Education (z) | 1.10 | [1.00, 1.22] | 0.0611 |
| Income: Medium (ref = Low) | 0.80 | [0.62, 1.03] | 0.0851 |
| Income: High (ref = Low) | 0.68 | [0.52, 0.89] | 0.0046 |
| News interest | 0.91 | [0.80, 1.03] | 0.1376 |
| Political interest | 0.91 | [0.81, 1.02] | 0.1022 |
| Ideology: Left (ref = Center) | 1.01 | [0.80, 1.28] | 0.9212 |
| Ideology: Right (ref = Center) | 0.76 | [0.60, 0.97] | 0.0289 |
| General news trust | 0.45 | [0.41, 0.49] | < 1e-16 |
| Social media news use | 0.99 | [0.80, 1.23] | 0.9403 |
| *Model statistics* | | | |
| Var(country) random intercept | 0.046 | | |
| SD(country) random intercept | 0.214 | | |
| ICC country | 0.014 | | |
| ICC market | – (country-only RE) | | |
| Marginal $R^2$ (fixed) | 0.296 | | |
| Conditional $R^2$ (fixed + random) | 0.305 | | |
| N (observations) | 2,625 | | |
| N countries | 47 | | |
| N markets | – | | |
| AIC | 2750.9 | | |
| Deviance (-2LL) | 2720.9 | | |
| log-likelihood | -1360.4 | | |

*Note.* Two-sided; confirmatory.

## Supplementary Table 13

*The Resigned-vs-Confident (2026) and AI-Comfort-Analog (2025) Delegation Contrast Under Two Freedom Indices and Several Trust Cutpoints, One Line per Model*

| Model (source) | Wave | N | OR | 95% CI | N countries | Marg. $R^2$ | Cond. $R^2$ |
| --- | --- | --- | --- | --- | --- | --- | --- |
| RSF, registered, absolute cut (conf T4) | 2026 | 2,625 | 1.28 | [1.14, 1.43] | 47 | 0.296 | 0.305 |
| V-Dem, registered, absolute cut (conf T4 companion) | 2026 | 2,625 | 1.19 | [1.04, 1.36] | 47 | 0.279 | 0.298 |
| RSF, full-wave, absolute cut (posthoc T9.5) | 2026 | 5,245 | 1.20 | [1.08, 1.33] | 46 | 0.327 | 0.334 |
| RSF, full-wave, within-country standardized cut (T9.5) | 2026 | 7,521 | 1.09 | [0.87, 1.35] | 46 | 0.219 | 0.295 |
| RSF, full-wave, platform-relative cut (T9.5) | 2026 | 4,811 | 0.96 | [0.88, 1.05] | 46 | 0.018 | 0.024 |
| RSF, registered, absolute cut (conf T4) | 2025 | 4,033 | 1.14 | [0.99, 1.31] | 47 | 0.080 | 0.125 |
| V-Dem, registered, absolute cut (conf T4 companion) | 2025 | 4,033 | 1.13 | [0.97, 1.32] | 47 | 0.075 | 0.122 |
| RSF, full-wave, absolute cut (posthoc T9.5) | 2025 | 3,962 | 1.09 | [0.92, 1.30] | 46 | 0.089 | 0.132 |
| RSF, full-wave, within-country z cut (T9.5) | 2025 | 5,225 | 0.94 | [0.82, 1.08] | 46 | 0.107 | 0.136 |
| RSF, full-wave, autonomy-relative cut (2025 substitute) | 2025 | 2,569 | 1.25 | [1.11, 1.40] | 46 | 0.028 | 0.037 |

*Note.* OR > 1 means resigned delegation is relatively more common where the press is freer. Two families of models are combined and labeled: the registered models (users with non-neutral trust, absolute cutpoint, country-only random intercept), and post hoc full-wave cutpoint sensitivity analyses. The two families use different samples and study halves, so rows should not be differenced across families; N, number of countries and Nakagawa $R^2$ are shown for every model. Confirmatory for the two registered RSF rows, post hoc otherwise. The 2025 contrast uses the AI-comfort analog, not the same trust construct as 2026.

## Supplementary Table 14

*Full H4-Moderator Model: Non-Verification (Rarely or Never Clicking Through to Sources) on RSF Press Freedom Plus Individual AI-News Trust, AI-News Users in the Markets Where the Item Was Fielded, 2026 Wave*

*2026 wave (non-verification; AI-news trust moderator)*

| Predictor | OR | 95% CI | p |
|---|---:|:---:|---:|
| Intercept | 2.19 | [1.11, 4.36] | 0.0247 |
| RSF press freedom (2026 ed.) | 1.09 | [0.93, 1.27] | 0.3044 |
| AI-news trust (individual, z) † | 0.69 | [0.60, 0.80] | 3.6e-07 |
| Age (per 10 yrs, centered at 45) | 1.05 | [0.96, 1.14] | 0.2983 |
| Age squared | 1.00 | [0.95, 1.05] | 0.9568 |
| Female | 1.02 | [0.79, 1.33] | 0.8612 |
| Education (z) | 0.94 | [0.82, 1.08] | 0.3799 |
| Income: Medium (ref = Low) | 0.80 | [0.57, 1.12] | 0.1967 |
| Income: High (ref = Low) | 0.83 | [0.58, 1.18] | 0.2900 |
| News interest | 0.66 | [0.55, 0.79] | 4.9e-06 |
| Political interest | 0.93 | [0.79, 1.09] | 0.3775 |
| Ideology: Left (ref = Center) | 1.02 | [0.73, 1.43] | 0.9143 |
| Ideology: Right (ref = Center) | 1.12 | [0.82, 1.53] | 0.4942 |
| General news trust | 0.98 | [0.86, 1.11] | 0.7582 |
| Social media news use | 0.69 | [0.53, 0.90] | 0.0072 |
| *Model statistics* | | | |
| Var(country) random intercept | 0.017 | | |
| SD(country) random intercept | 0.129 | | |
| ICC country | 0.005 | | |
| ICC market | – (country-only RE) | | |
| Marginal $R^2$ (fixed) | 0.140 | | |
| Conditional $R^2$ (fixed + random) | 0.144 | | |
| N (observations) | 1,866 | | |
| N countries | 26 | | |
| N markets | – | | |
| AIC | 1580.5 | | |
| Deviance (-2LL) | 1548.5 | | |
| log-likelihood | -774.2 | | |

*Note.* Confirmatory.

## Supplementary Table 15

*H4 Press-Freedom Association Among AI-News Users, One Line per Model: Non-Verification on RSF Press Freedom (Primary), AI Readiness, and V-Dem (≤2024, Alternative), Each Under Coding A (999 = Missing, Primary) and Coding B (999 = 1), 2026 Wave*

*2026 wave (non-verification; codings A and B)*

| Model | term | OR | 95% CI | p |
| --- | --- | --- | --- | --- |
| Non-verification ~ RSF 2026, coding A (999=NA) [primary] | rsf26_z | 1.11 | [0.95, 1.30] | 0.2 |
| Non-verification ~ RSF 2026, coding B (999=1) [robustness] | rsf26_z | 1.12 | [0.94, 1.34] | 0.19 |
| Non-verification ~ AI readiness, coding A | ready_z | 1.11 | [0.93, 1.32] | 0.25 |
| Non-verification ~ AI readiness, coding B | ready_z | 1.16 | [0.97, 1.40] | 0.11 |
| Non-verification ~ V-Dem <=2024, coding A [alt. measure] | vdem_z | 1.24 | [1.00, 1.53] | 0.048 |
| Non-verification ~ V-Dem <=2024, coding B [alt. measure] | vdem_z | 1.28 | [1.02, 1.61] | 0.036 |

*Note.* Confirmatory.

## Supplementary Table 16

*Weighted Share Endorsing Each Chatbot Task by Delegator Cell (Confident, Ambivalent, Resigned), 2026 Wave*

*2026 wave: chatbot tasks*

| Task | Group | Confident | Ambivalent | Resigned |
| --- | --- | ---: | ---: | ---: |
| Summarize a news story | acquisition | 39.6 | 31.2 | 28.9 |
| Follow-up question about a story | comprehension | 47.9 | 37.7 | 38.0 |
| Find or evaluate a news source | source_evaluation | 39.8 | 27.9 | 27.7 |
| How the news media works | media_knowledge | 29.1 | 19.7 | 16.5 |
| Give me the latest news | acquisition | 41.9 | 32.1 | 27.1 |
| Turn text into audio/video | comprehension | 27.1 | 17.4 | 15.6 |
| Make a story easier to understand | comprehension | 35.6 | 27.1 | 23.9 |
| Other | excluded | 1.8 | 2.8 | 2.8 |
| Don’t know | excluded | 4.6 | 13.6 | 13.8 |

*Note.* Descriptive; post hoc.

## Supplementary Table 17

*Full H5 Cross-Level Interaction Model, Both Waves: Weekly AI-News Use on Press Freedom, the Individual Trust Measure, and Their Interaction, With the Full Individual Control Block and Crossed Country and Language-Market Random Intercepts*

*Both waves in one table. 2026: confirmation half, RSF 2026 edition, individual measure = AI-news trust. 2025: full wave, RSF 2025 edition, individual measure = AI comfort with news made mostly by AI, the declared 2025 analog (a different item, so the 2026 and 2025 coefficients on that row and on the interaction are not the same construct).*

| Predictor | 2026 OR | 2026 95% CI | 2026 p | 2025 OR | 2025 95% CI | 2025 p |
|---|---|---|---|---|---|---|
| Intercept | 0.02 | [0.02, 0.03] | < 1e-16 | 0.01 | [0.01, 0.01] | < 1e-16 |
| RSF press freedom (wave-matched ed.) | 0.85 | [0.77, 0.94] | 0.00134 | 0.85 | [0.77, 0.95] | 0.0024 |
| Individual trust measure (z): 2026 AI-news trust; 2025 AI comfort | 1.69 | [1.63, 1.76] | < 1e-16 | 1.65 | [1.60, 1.70] | < 1e-16 |
| Internet penetration | 0.95 | [0.87, 1.05] | 0.31555 | 0.95 | [0.87, 1.04] | 0.2781 |
| Age (per 10 yrs, centered at 45) | 0.73 | [0.71, 0.75] | < 1e-16 | 0.68 | [0.66, 0.70] | < 1e-16 |
| Age squared | 0.99 | [0.97, 1.01] | 0.17577 | 1.01 | [0.99, 1.02] | 0.2514 |
| Female | 1.01 | [0.94, 1.09] | 0.81680 | 0.90 | [0.85, 0.96] | 0.0011 |
| Education (z) | 1.11 | [1.07, 1.16] | 1.4e-07 | 1.15 | [1.11, 1.18] | 1.0e-15 |
| Income: Medium (ref = Low) | 0.99 | [0.89, 1.09] | 0.80739 | 1.12 | [1.03, 1.21] | 0.0092 |
| Income: High (ref = Low) | 1.20 | [1.08, 1.33] | 0.00101 | 1.34 | [1.23, 1.47] | 1.7e-10 |
| News interest | 1.14 | [1.08, 1.20] | 1.4e-06 | 1.18 | [1.13, 1.23] | 3.7e-13 |
| Political interest | 1.33 | [1.27, 1.40] | < 1e-16 | 1.26 | [1.21, 1.31] | < 1e-16 |
| Ideology: Left (ref = Center) | 0.93 | [0.84, 1.02] | 0.11856 | 0.95 | [0.88, 1.03] | 0.1863 |
| Ideology: Right (ref = Center) | 1.02 | [0.92, 1.12] | 0.75644 | 0.91 | [0.83, 0.98] | 0.0185 |
| General news trust | 0.89 | [0.86, 0.92] | 5.9e-10 | 0.96 | [0.93, 0.99] | 0.0032 |
| Social media news use | 2.02 | [1.86, 2.20] | < 1e-16 | 1.75 | [1.63, 1.87] | < 1e-16 |
| RSF × individual trust measure † | 1.07 | [1.03, 1.11] | 0.00011 | 1.10 | [1.06, 1.13] | 6.5e-10 |
| *Model statistics* | | | | | | |
| Var(market) random intercept | 0.004 | | | 0.048 | | |

| Predictor | 2026 OR | 2026 95% CI | 2026 p | 2025 OR | 2025 95% CI | 2025 p |
| --- | --- | --- | --- | --- | --- | --- |
| Var(country) random intercept | 0.065 | | | 0.025 | | |
| SD(market) random intercept | 0.061 | | | 0.218 | | |
| SD(country) random intercept | 0.255 | | | 0.160 | | |
| ICC country | 0.019 | | | 0.008 | | |
| ICC market | 0.001 | | | 0.014 | | |
| Marginal $R^2$ (fixed) | 0.267 | | | 0.279 | | |
| Conditional $R^2$ (fixed + random) | 0.282 | | | 0.294 | | |
| N (observations) | 33,702 | | | 63,667 | | |
| N countries | 46 | | | 46 | | |
| N markets | 53 | | | 53 | | |
| AIC | 20259.2 | | | 30716.5 | | |
| Deviance (-2LL) | 20221.2 | | | 30678.5 | | |
| log-likelihood | -10110.6 | | | -15339.2 | | |

*Note.* The 2026 columns use AI-news trust (RSF 2026 ed.; n = 33,702, confirmation half); the 2025 columns use the declared AI-comfort analog (RSF 2025 ed.; n = 63,667, full wave). Confirmatory.

## Supplementary Table 18

*Press Freedom Entered Jointly With AI Readiness or GDP per Capita: Weekly AI-News Use, Full 2026 and 2025 Waves*

| Model | N | Countries | Press freedom (RSF, wave-matched ed.) | AI readiness | log GDP pc (PPP) | Internet penetration | Marginal $R^2$ |
| --- | --- | --- | --- | --- | --- | --- | --- |
| *2026 wave (full)* | | | | | | | |
| Registered H1 form, refitted: press freedom + internet | 67,460 | 46 | 0.85 [0.76, 0.95] | | | 0.90 [0.81, 1.00] | 0.219 |
| Registered H2 form, refitted: AI readiness | 69,115 | 47 | | 0.83 [0.75, 0.92] | | | 0.206 |
| Press freedom + AI readiness | 69,115 | 47 | 0.85 [0.75, 0.96] | 0.92 [0.81, 1.04] | | | 0.212 |
| Press freedom + AI readiness + internet | 67,460 | 46 | 0.86 [0.76, 0.97] | 0.97 [0.84, 1.12] | | 0.91 [0.80, 1.04] | 0.219 |

| Model | N | Countries | Press freedom (RSF, wave-matched ed.) | AI readiness | log GDP pc (PPP) | Internet penetration | Marginal $R^2$ |
| --- | --- | --- | --- | --- | --- | --- | --- |
| Press freedom + GDP | 67,460 | 46 | 0.86 [0.76, 0.98] | | 0.89 [0.79, 1.01] | | 0.217 |
| Press freedom + GDP + internet | 67,460 | 46 | 0.86 [0.76, 0.98] | | 0.95 [0.80, 1.12] | 0.93 [0.80, 1.08] | 0.220 |
| *2025 wave (full)* | | | | | | | |
| Registered H1 form, refitted: press freedom + internet | 67,228 | 46 | 0.84 [0.75, 0.94] | | | 0.92 [0.83, 1.02] | 0.238 |
| Registered H2 form, refitted: AI readiness | 68,931 | 47 | | 0.86 [0.78, 0.95] | | | 0.222 |
| Press freedom + AI readiness | 68,931 | 47 | 0.81 [0.72, 0.92] | 0.98 [0.87, 1.11] | | | 0.229 |
| Press freedom + AI readiness + internet | 67,228 | 46 | 0.83 [0.73, 0.94] | 1.05 [0.91, 1.21] | | 0.90 [0.79, 1.02] | 0.238 |
| Press freedom + GDP | 67,228 | 46 | 0.85 [0.75, 0.97] | | 0.92 [0.81, 1.04] | | 0.236 |
| Press freedom + GDP + internet | 67,228 | 46 | 0.85 [0.75, 0.97] | | 0.96 [0.82, 1.14] | 0.94 [0.81, 1.08] | 0.239 |

*Note.* Odds ratio per 1 SD [95% CI]; a blank cell means the term is not in that model. Every model includes the full registered individual control set (including social media news use) and crossed country and language-market random intercepts. The first two rows of each wave refit the registered H1 and H2 forms on the full wave, as anchors for the joint models; the registered estimates are in Supplementary Table 5. AI readiness and GDP per capita ($r = 0.88$) are never entered together. Models with internet penetration or GDP exclude Taiwan, which lacks both. With 46 or 47 countries, a coefficient that weakens when a correlated country-level measure is added may reflect shared variance rather than the absence of an association. Country-level variance inflation factors, computed across the 47 or 48 countries with values on every country-level term in the model: press freedom + AI readiness, 1.51 (2026) and 1.57 (2025) for each term; press freedom + GDP, 1.56 (2026) and 1.63 (2025) for each term; with internet penetration added, AI

readiness 2.29 (2026) and 2.32 (2025) and log GDP per capita 3.17 (2026) and 3.20 (2025), the largest in any model. Post hoc and exploratory: specified after the registered results were known.

**Supplementary Figure 1**

*Specification Curves for the Three Multiverses, Both Waves*

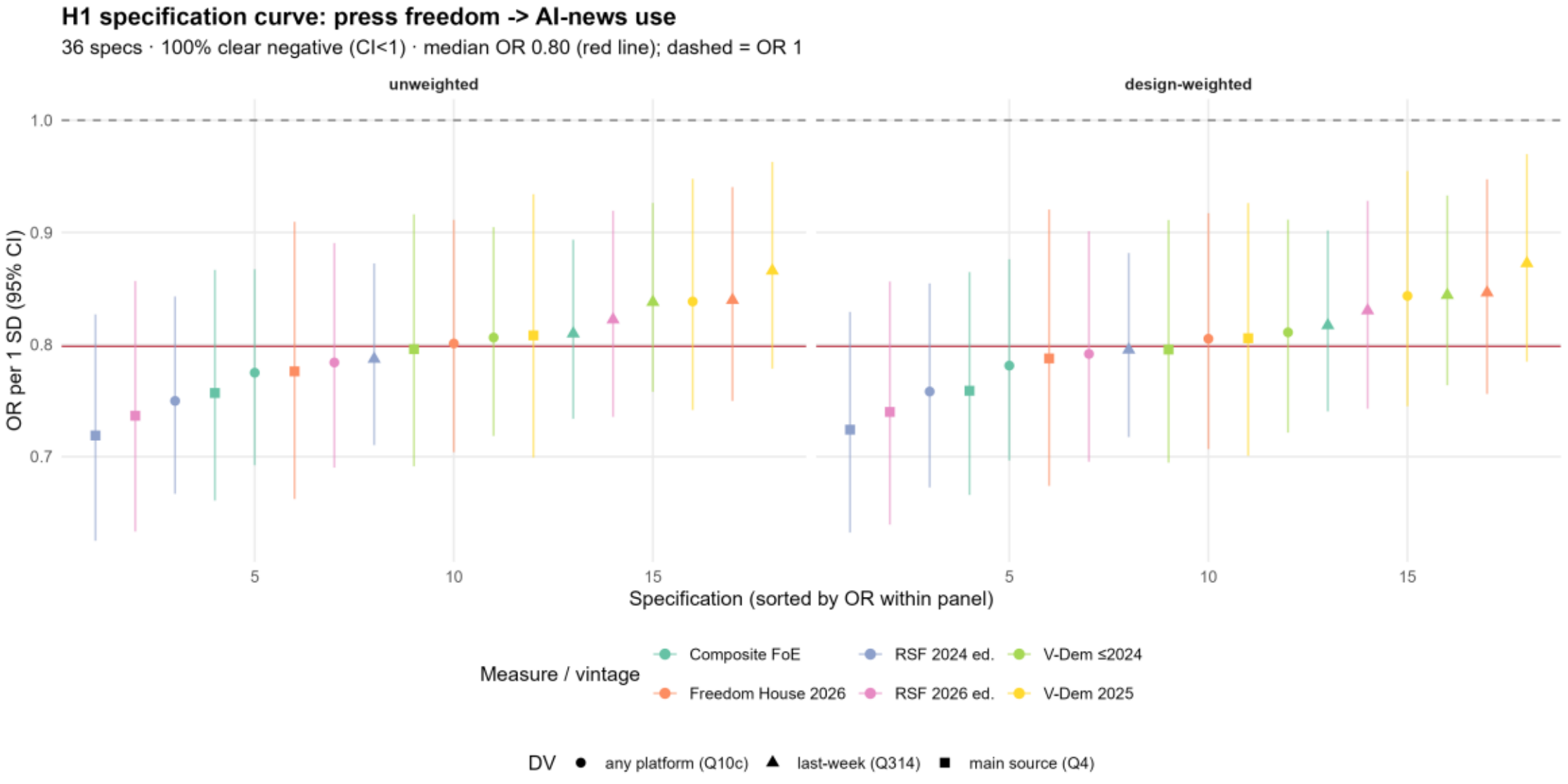

**a**

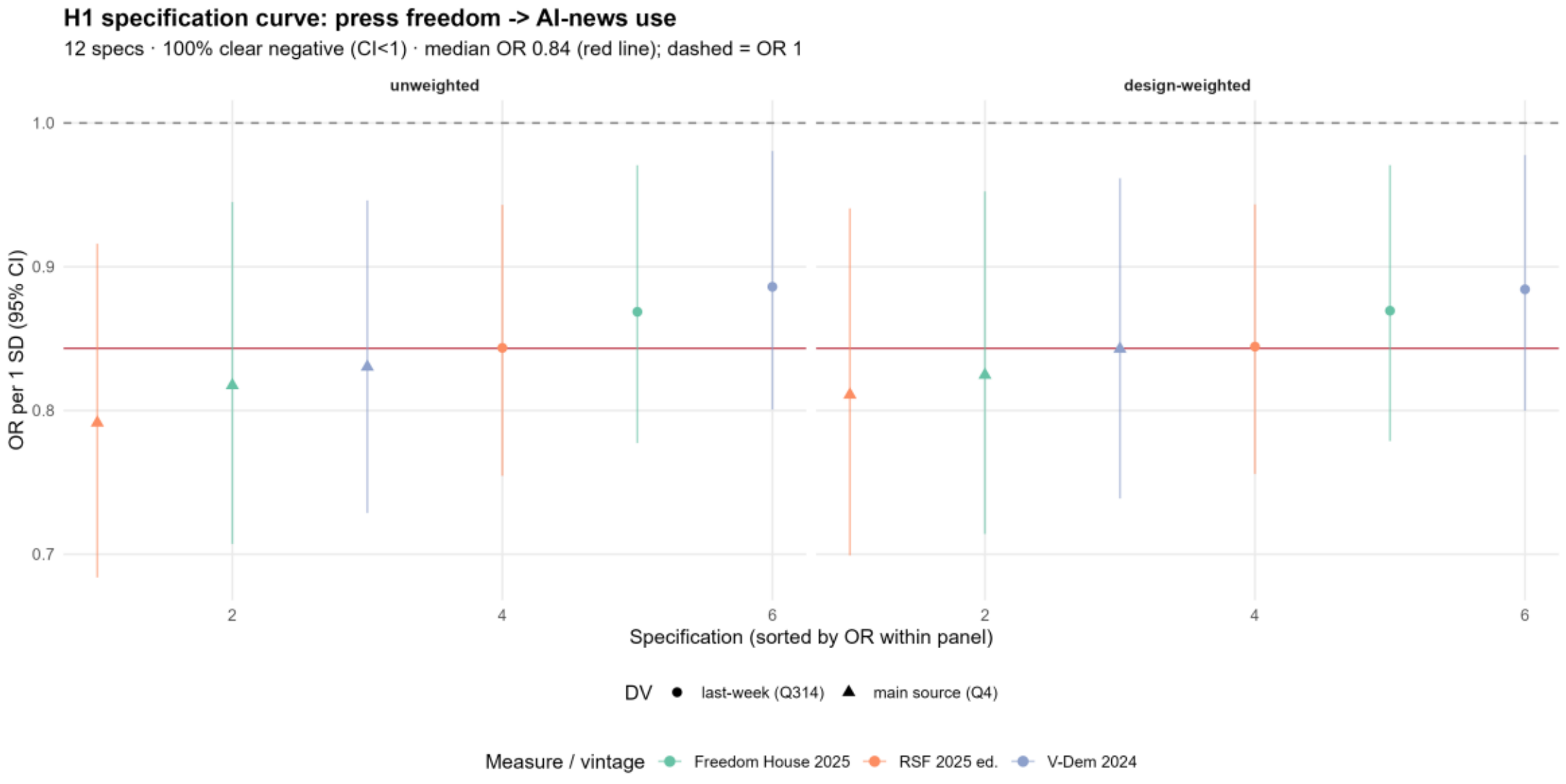

**b**

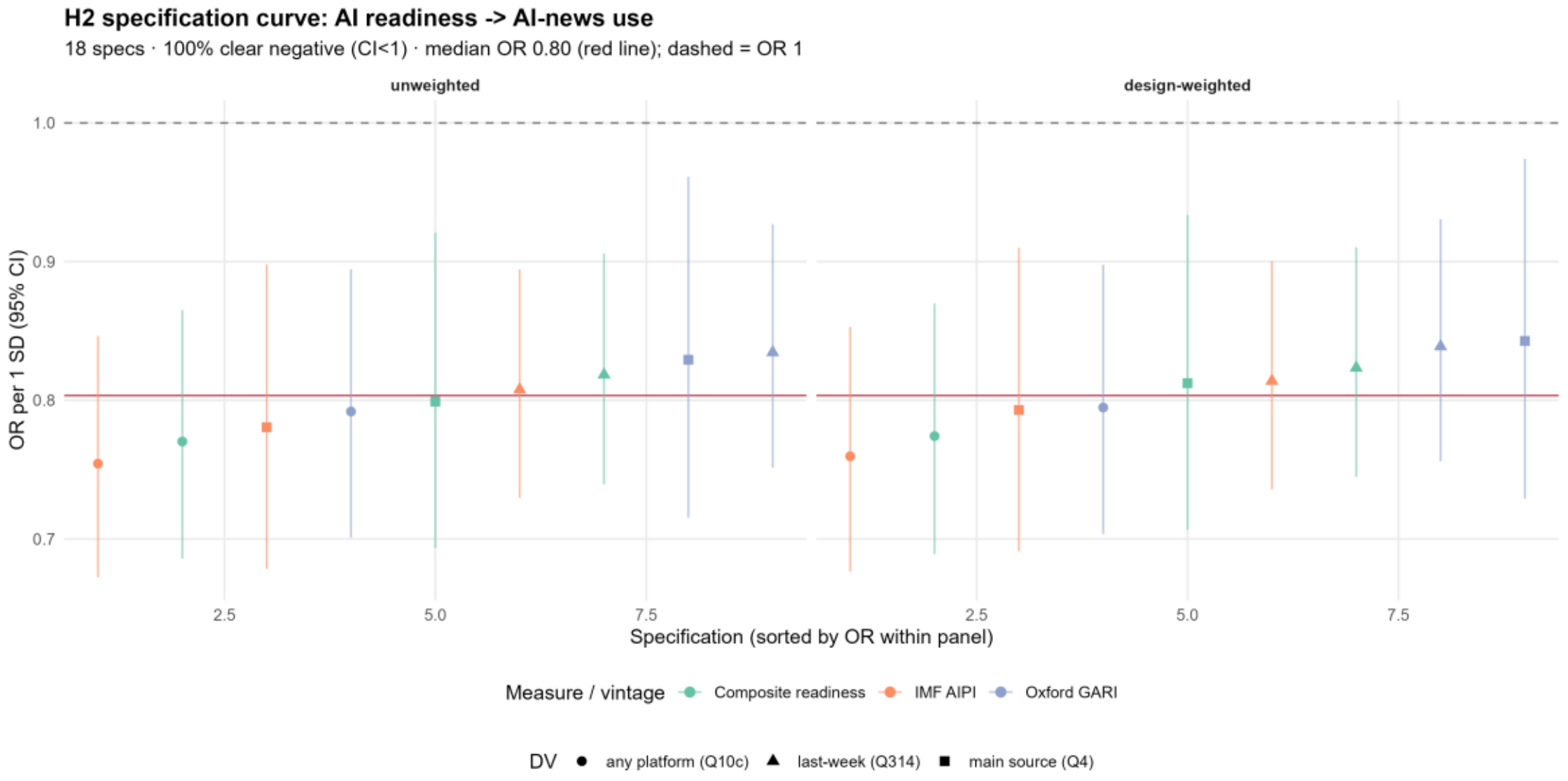

H2 specification curve: AI readiness -> AI-news use
18 specs · 100% clear negative (CI<1) · median OR 0.80 (red line); dashed = OR 1
unweighted
design-weighted
OR per 1 SD (95% CI)
1.0
0.9
0.8
0.7
2.5
5.0
7.5
2.5
5.0
7.5
Specification (sorted by OR within panel)
Measure / vintage
Composite readiness
IMF AIPI
Oxford GARI
DV
any platform (Q10c)
last-week (Q314)
main source (Q4)

**c**

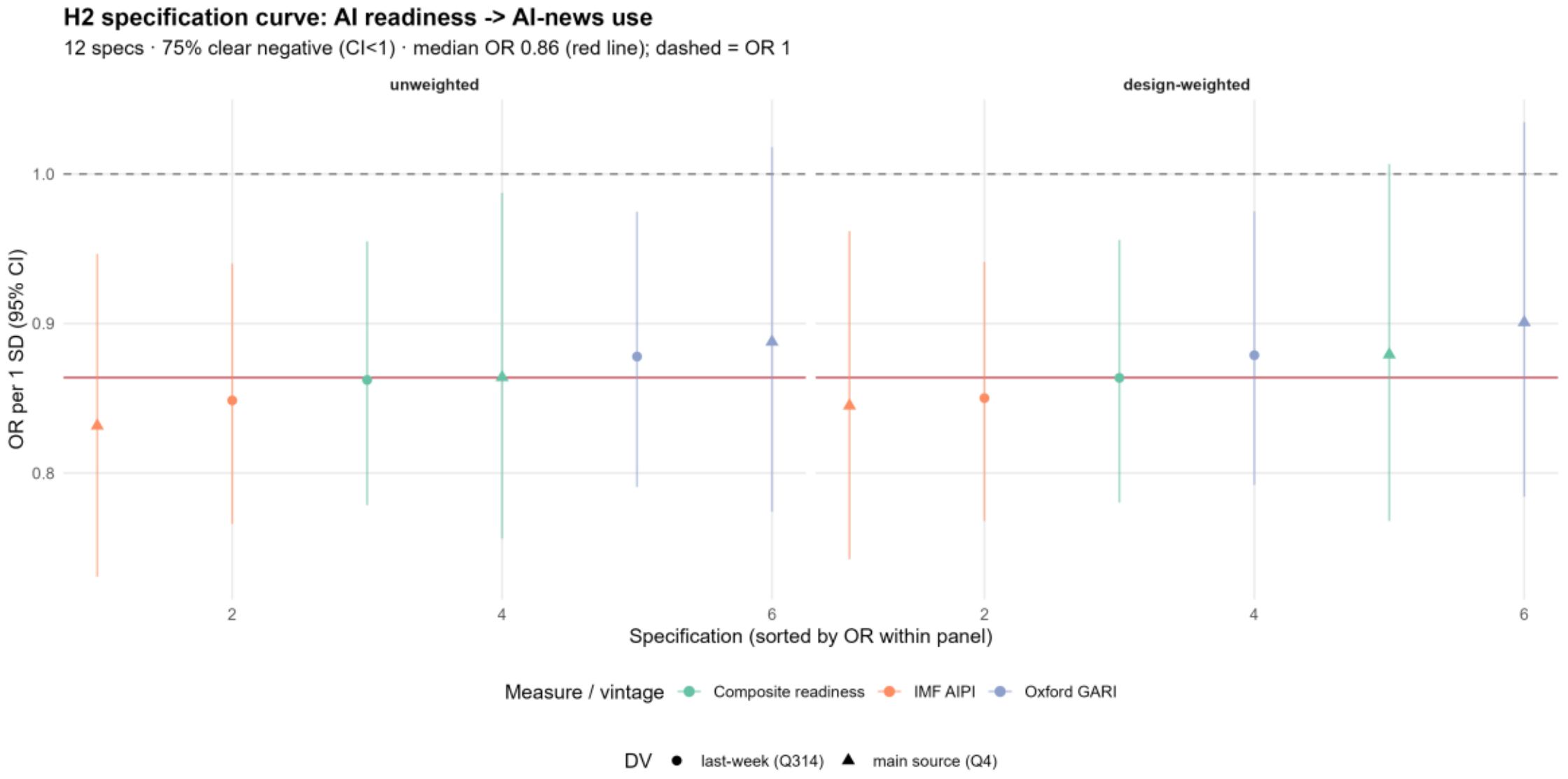

H2 specification curve: AI readiness -> AI-news use
12 specs · 75% clear negative (CI<1) · median OR 0.86 (red line); dashed = OR 1
unweighted
design-weighted
OR per 1 SD (95% CI)
1.0
0.9
0.8
2
4
6
2
4
6
Specification (sorted by OR within panel)
Measure / vintage
Composite readiness
IMF AIPI
Oxford GARI
DV
last-week (Q314)
main source (Q4)

**d**

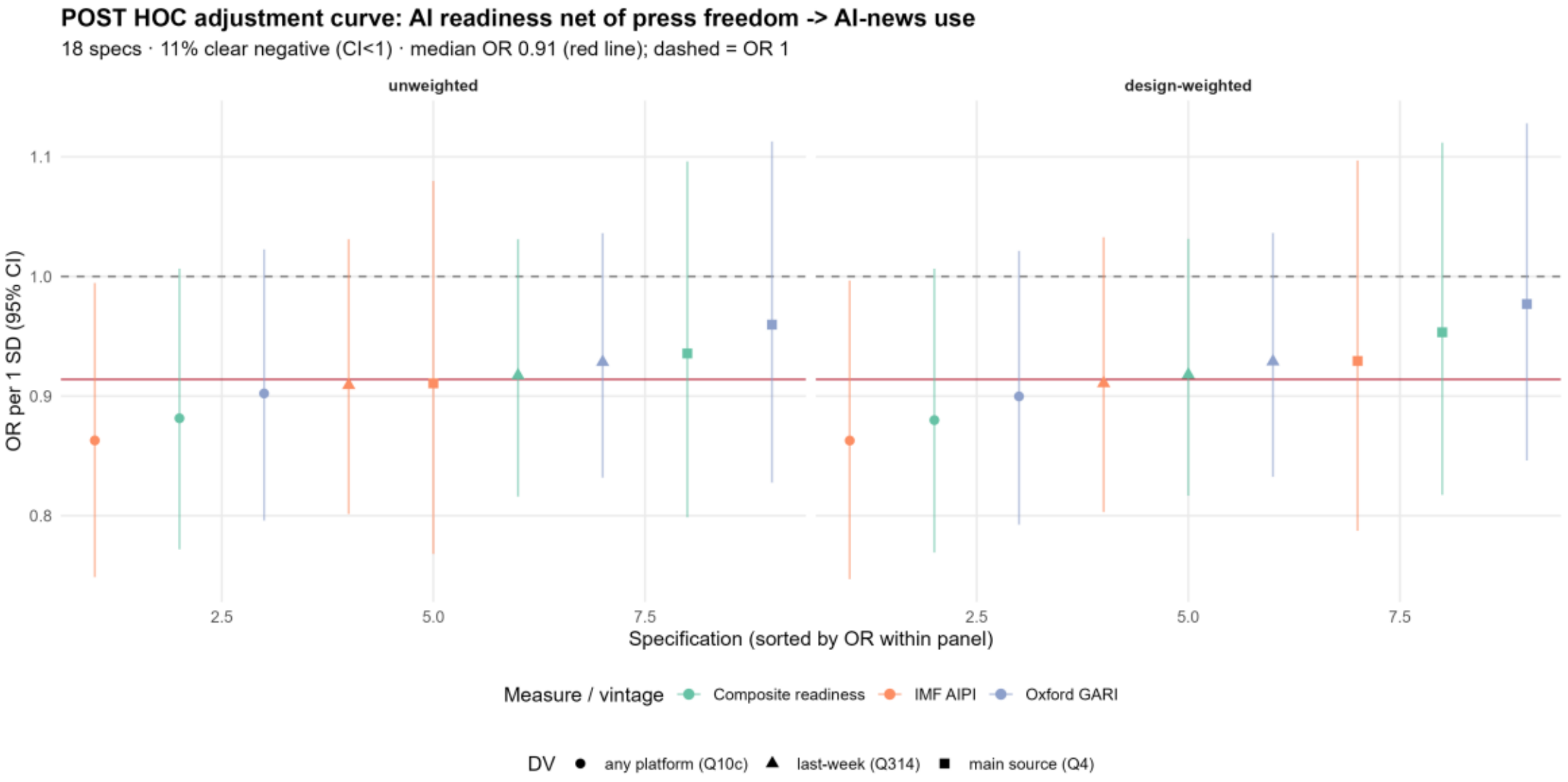

**e**

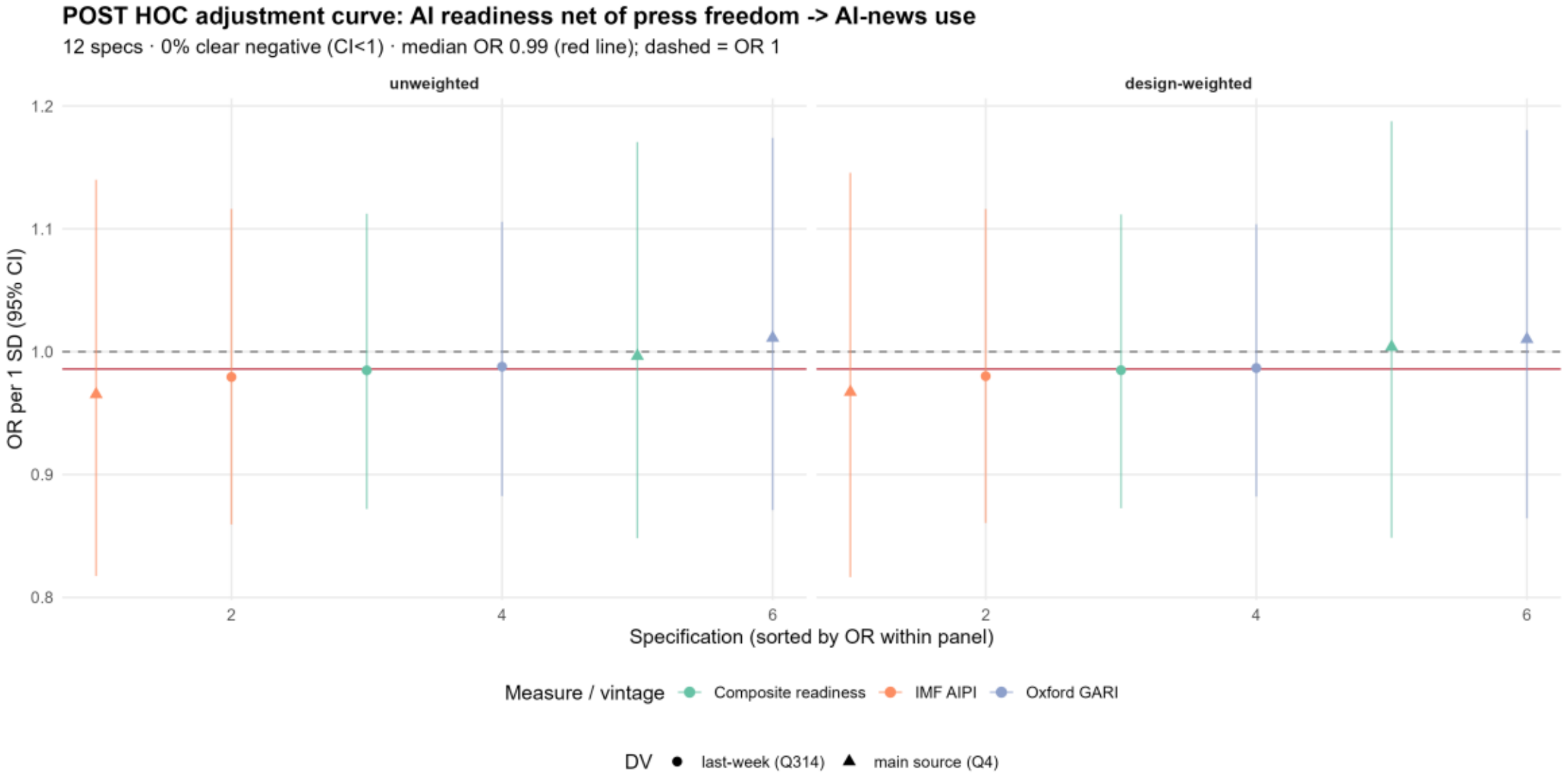

**f**

*Note.* **a, b**, Preregistered H1 multiverse (press freedom): 2026 confirmation half (36 specifications) and 2025 wave (12). **c, d**, Preregistered H2 multiverse (AI readiness): 2026 (18) and 2025 (12). **e, f**, Post hoc adjustment multiverse: the H2 grid with wave-matched RSF press freedom added to every specification, so readiness is estimated net of press freedom, 2026 (18) and 2025 (12). Each point is one model’s odds ratio per 1 SD of the focal measure with its Wald 95% interval, sorted within each weighting panel; color marks the measure and edition, shape the

outcome. The solid line is the median and the dashed line OR = 1. Grid definitions and the reasons the 2025 grids are smaller are in Supplementary Note 8.